\documentclass[aps,prx,reprint,superscriptaddress,longbibliography,amsmath,amssymb,floatfix]{revtex4-2}
\pdfoutput=1
\usepackage{amsmath,amssymb,amsthm}
\usepackage{float}
\usepackage{xcolor}
\usepackage{enumitem}
\usepackage{import}
\usepackage{verbatim}
\usepackage{newfloat}
\DeclareFloatingEnvironment[fileext=loa,listname={List of Algorithms},name=Algorithm,placement=tbp]{algorithm}
\usepackage{algpseudocode}

\newcommand{\stC}{\mathsf{c}}

\newcommand{\rsc}{\mathsf{sc}}
\newcommand{\rss}{\mathsf{ss}}

\newcommand{\QASST}{\mathrm{QASST}}
\newcommand{\SST}{\mathrm{SST}}
\newcommand{\conv}{\circledast}
\newcommand{\bigconv}{\mathop{\circledast}\limits}

\newcommand{\role}[2]{\mathrm{role}(#1\!\to\!#2)}

\theoremstyle{plain}
\newtheorem{theorem}{Theorem}[section]
\newtheorem{lemma}[theorem]{Lemma}
\newtheorem{corollary}[theorem]{Corollary}
\newtheorem{proposition}[theorem]{Proposition}

\theoremstyle{definition}
\newtheorem{definition}[theorem]{Definition}
\newtheorem{remark}[theorem]{Remark}

\theoremstyle{plain}

\usepackage[colorinlistoftodos]{todonotes}

\newcommand{\bra}[1]{\langle{#1}|}
\newcommand{\ket}[1]{|{#1}\rangle}

\newcommand{\miss}[1][]{\PackageWarning{miscite}{Missing citation\if\relax\detokenize{#1}\relax\else: #1\fi}{\color{red}\textbf{[cite\if\relax\detokenize{#1}\relax?\else: #1\fi]}}}

\makeatletter
\newcommand{\summaryparagraph}[1]{\@startsection{paragraph}{4}{\z@}{1.5ex plus .5ex minus .2ex}{-1em}{\normalfont\normalsize\bfseries}*{#1}}
\makeatother

\usepackage{xspace}
\makeatletter
\def\nn@capfirst#1#2\@nil{\MakeUppercase{#1}#2}
\newcommand{\SetJunction}[3]{%
  \def\junction{#1\xspace}
  \def\junctions{#2\xspace}
  \def\ajunction{#3 #1\xspace}%
  \def\Junction{\nn@capfirst#1\@nil\xspace}
  \def\Junctions{\nn@capfirst#2\@nil\xspace}%
  \def\Ajunction{\nn@capfirst#3\@nil{} #1\xspace}}
\newcommand{\SetLeafynode}[3]{%
  \def\leafynode{#1\xspace}
  \def\leafynodes{#2\xspace}
  \def\aleafynode{#3 #1\xspace}%
  \def\Leafynode{\nn@capfirst#1\@nil\xspace}
  \def\Leafynodes{\nn@capfirst#2\@nil\xspace}%
  \def\Aleafynode{\nn@capfirst#3\@nil{} #1\xspace}}
\makeatother
\SetJunction{junction}{junctions}{a}
\SetLeafynode{occupied node}{occupied nodes}{an}

\makeatletter
\def\nn@capfirst#1#2\@nil{\MakeUppercase{#1}#2}   %

\newcommand{\SetLComp}[7]{%
  \def\localcomp{#1\xspace}
  \def\localcomps{#2\xspace}
  \def\alocalcomp{#3 #1\xspace}%
  \def\Localcomp{\nn@capfirst#1\@nil\xspace}
  \def\Localcomps{\nn@capfirst#2\@nil\xspace}%
  \def\Alocalcomp{\nn@capfirst#3\@nil{} #1\xspace}%
  \def\locallyequivalent{#4\xspace}
  \def\localequivalence{#5\xspace}
  \def\Locallyequivalent{\nn@capfirst#4\@nil\xspace}%
  \def\Localequivalence{\nn@capfirst#5\@nil\xspace}%
  \def\localcomporbit{#6\xspace}
  \def\localcomporbits{#7\xspace}}

\SetLComp{local complementation}{local complementations}{a}%
         {locally equivalent}{local equivalence}{local complementation orbit}{local complementation orbits}

\makeatletter

\newcommand{\SetConfig}[3]{%
  \def\config{#1\xspace}%
  \def\configs{#2\xspace}%
  \def\aconfig{#3 #1\xspace}%
  \def\Config{\nn@capfirst#1\@nil\xspace}%
  \def\Configs{\nn@capfirst#2\@nil\xspace}%
  \def\Aconfig{\nn@capfirst#3\@nil{} #1\xspace}}
\makeatother
\SetConfig{configuration}{configurations}{a}
\newcommand{\blockingform}{blocking form\xspace}

\newcommand{\nubit}[2]{x_{#1\to #2}}
\newcommand{\tnode}{t}     %
\newcommand{\tnodeb}{{t'}}   %

\makeatletter
\newcommand{\SetChildKinds}[4]{%
  \def\free{#1\xspace}%
  \def\Free{\nn@capfirst#1\@nil\xspace}%
  \def\afree{#2 #1\xspace}%
  \def\Afree{\nn@capfirst#2\@nil{} #1\xspace}%
  \def\pinned{#3\xspace}%
  \def\Pinned{\nn@capfirst#3\@nil\xspace}%
  \def\apinned{#4 #3\xspace}%
  \def\Apinned{\nn@capfirst#4\@nil{} #3\xspace}}
\makeatother
\SetChildKinds{free}{a}{pinned}{a}

\makeatletter
\newcommand{\SetAnchor}[3]{%
  \def\anchor{#1\xspace}%
  \def\anchors{#2\xspace}%
  \def\ananchor{#3 #1\xspace}%
  \def\Anchor{\nn@capfirst#1\@nil\xspace}%
  \def\Anchors{\nn@capfirst#2\@nil\xspace}%
  \def\Ananchor{\nn@capfirst#3\@nil{} #1\xspace}}
\makeatother
\SetAnchor{normal center}{normal centers}{a}
\newcommand{\anchorof}[1]{z(#1)}

\newcommand{\edgetype}[2]{\tau(#1,#2)}

\usepackage[colorlinks,linkcolor=blue,urlcolor=blue,citecolor=blue]{hyperref}

\begin{document}

\author{Lukas Haller}
\affiliation{Max Planck Institute for the Physics of Complex Systems, 01087 Dresden, Germany}
\email{haller@pks.mpg.de}

\author{Roderich Moessner}
\affiliation{Max Planck Institute for the Physics of Complex Systems, 01087 Dresden, Germany}

\author{Pieter W. Claeys}
\affiliation{School of Physics, Trinity College Dublin, Dublin 2, Ireland}

\title{Complete classification of distance-hereditary graphs and graph states:\\
Local complementation orbits and entanglement classes}
\date{\today}

\begin{abstract}
    The classification of graphs is an important problem in both graph theory and quantum information.
    Graphs support a notion of local equivalence through local complementation, with the corresponding graph states in quantum information supporting a similar notion of equivalence under stochastic local operations and classical communication (SLOCC).
    For distance-hereditary (DH) graphs, whose graph states include GHZ, linear cluster, and repeater states, the two notions are known to coincide.
    We present a complete classification of the equivalence classes known as local complementation orbits for all labeled DH graphs. This directly yields an entanglement classification for the corresponding graph states that extends to all stabilizer states of entanglement width at most one.
    We show that these classes are fully determined by bipartite entanglement.
    In graph-theoretical terms, a DH graph is related by local complementations to every graph with the same cut-rank function, proving for DH graphs a conjecture of Bouchet that is false in general.

    Our classification builds on the split decomposition of graphs. We find a local complementation invariant bit for every junction of the strong split tree of the graph, i.e.\ every inner node with no graph vertex attached.
    The strong split tree and these bits completely specify each orbit, and a strong split tree with $\beta$ junctions carries exactly $2^\beta$ orbits. The tree and the bits are both determined by bipartite entanglement, with each bit given by the parity of the entanglement across a single bipartition read off from the tree.
    The classification is constructive and gives efficient algorithms to decide local equivalence in linear time, reach a normal form, and compute orbit sizes.
\end{abstract}

\maketitle

There are strong connections between graph theory and quantum information theory. The most direct link is provided by graph states, for which a graph gives a recipe for preparing a quantum state, with the vertices of the graph corresponding to the different quantum bits~\cite{HeinReview2006}.
Such graph states are widely used in quantum error correction~\cite{Gottesman1997,SchlingemannWerner2001}, as resources for measurement-based quantum computation~\cite{RaussendorfBriegel2001,RBB2003}, and in quantum communication~\cite{MarkhamSanders2008,HahnPappaEisert2019}.
Another close connection between the two fields is their interest in the problem of classification under local transformations.
On the graph side, graphs can be transformed under \emph{\localcomp}, where \localcomp at a vertex toggles the edges between the neighbors of this vertex~\cite{Kotzig1968,KimOum2024}.
Graphs related by a series of \localcomps are called \locallyequivalent, and we call the equivalence classes \emph{\localcomporbits}.
On the quantum side, there is a direct counterpart: two graph states are \emph{local Clifford (LC) equivalent} if and only if their graphs are related by a sequence of \localcomps~\cite{VdN2004graphical}.
LC operations are those single-qubit gates that map Pauli operators to Pauli operators. These operations are only a small part of what separated parties can do when each holds one qubit of a shared quantum state. If they only need to achieve a transformation with nonzero probability, the most general such operations are stochastic local operations and classical communication (SLOCC).
Correspondingly, an important problem in quantum information theory is classifying the entanglement classes of multiparty states, which are usually defined precisely by interconvertibility under SLOCC~\cite{DurVidalCirac2000}.

Such multipartite entanglement classes are in general difficult to characterize. Graph states present a natural class to explore this problem because of their efficient classical representation and their various applications.
Since LC operations are a subset of SLOCC operations, states in the same LC class lie in the same entanglement class, but the converse can fail. For graph states, SLOCC equivalence coincides with equivalence under local unitaries (LU)~\cite{VdNMTNS2004}, and LC equivalence agrees with LU equivalence on up to $26$ qubits~\cite{Claudet2026minimal}, but not in general~\cite{Ji2010}.
Whenever LU and LC equivalence coincide, classifying graphs up to \localcomp is equivalent to classifying the entanglement of the corresponding states.
However, for general graphs and graph states, no such classification is known.
Whether two given graph states are equivalent can be decided under LC operations in $O(n^4)$ time~\cite{Bouchet1991} and under LU operations in quasi-polynomial time~\cite{ClaudetPerdrix2025ICALP}. While these algorithms answer the question for one pair of states at a time, they do not provide a structural classification.

Beyond its fundamental interest, such a classification would be of practical use.
A description of the classes is the starting point for preparing a state through the member of its orbit with the fewest edges, which minimizes the number of entangling gates in the standard preparation.
Such a description is also a first step toward the vertex-minor problem~\cite{Oum2005,KimOum2024}, which asks which graph states can be obtained from a resource state by LC operations, local Pauli measurements and classical communication~\cite{HEB2004,DahlbergWehner2018}, e.g. to distribute GHZ states or Bell pairs in a network~\cite{HahnPappaEisert2019,DHW2020Bell}.
A general classification is not expected to be simple, since related problems are known to be hard. Counting the graphs in a \localcomporbit is in general \#P-complete~\cite{DHW2020count}, and the vertex-minor problem is NP-complete~\cite{DHW2020transform,DHW2020Bell,DHW2022vm}.
Still, partial classifications have been obtained: The orbits of all graphs have been computed for up to $12$ qubits (up to relabeling)~\cite{DanielsenParker2006}, and as labeled orbits for up to $8$ qubits~\cite{Adcock2020}. Bouchet characterized the graphs \locallyequivalent to a tree~\cite{Bouchet1988Trees} and counted the graphs in the orbits of paths and cycles~\cite{Bouchet1993}. The orbits of complete bipartite graphs, repeater graphs, complete multipartite graphs and clique-stars have also been determined~\cite{Tzitrin2018,CNN2026}.

All of these examples, except the cycles of length at least five, belong to small subfamilies of the general class of \emph{distance-hereditary (DH) graphs}. DH graphs are those in which every connected induced subgraph preserves the distances between its vertices~\cite{Howorka1977}, or equivalently, the graphs of rank-width at most one~\cite{Oum2005}. Since the entanglement width of a graph state equals the rank-width of its graph~\cite{VdNMiyake2006}, DH graph states are exactly the graph states of entanglement width at most one.
DH graphs are closed under \localcomp~\cite{Bouchet1988Trees}, and their graph states include those of all trees, among them the GHZ and linear cluster states, as well as repeater graph states~\cite{Azuma2015}.
Up to local Clifford operations, general DH graph states can be constructed by fusing small star and complete graph states via projections along a tree~\cite{BrowneRudolph2005,LeeJeong2023,CNNBM2026}.
DH graphs are also circle graphs~\cite{Bouchet1988Trees}, and for circle graph states it was recently found that LC and LU equivalence coincide~\cite{Hahn2026circle}. As we discussed above, this implies that DH graph states are among those for which the SLOCC classes coincide with the \localcomporbits of the corresponding graphs, so any classification of the \localcomporbits becomes one of entanglement classes.

In this paper, we present a complete and explicit classification of the \localcomporbits of \emph{all} labeled DH graphs. This classification in turn leads to a complete entanglement (SLOCC) classification of all DH graph states. Since every stabilizer state is LC equivalent to a graph state~\cite{VdN2004graphical}, the classification also extends to all stabilizer states of entanglement width at most one~(Theorem~\ref{thm:entanglement-classification}).

Our classification builds on the canonical decomposition of graphs into smaller units, the so-called split decomposition~\cite{Cunningham1982}, which we introduce in detail in Section~\ref{sec:intro_quantum_to_qasst}. Any connected graph is represented by its canonical \emph{strong split tree} (SST), a tree with auxiliary inner nodes and the graph vertices (the qubits) as leaves, together with a so-called \config that assigns to each inner node of the SST a graph with one vertex for each of its incident tree edges~(Fig.~\ref{Fig:QASST_and_local_complementation}). For DH graphs, these are stars or cliques~\cite{GioanPaul2012,HammerMaffray1990}. There is an intuitive connection to the fusion-based preparation of DH graph states above: the \config of each inner node gives the small star and complete graph states to be fused, and the SST is roughly speaking the fusion tree.
The SST is determined by the cut-rank one bipartitions of the graph, or equivalently, the bipartitions across which the corresponding graph state carries exactly one bit of entanglement (an `ebit')~\cite{Cunningham1982,KimOum2024}. It is therefore LU invariant~\cite{HEB2004}, and graphs in the same orbit differ only in their \configs, so the classification reduces to deciding which \configs on a given SST lie in the same \localcomporbit.

Some previous classifications also use the split decomposition but cover only subfamilies of DH graphs.
Bouchet showed that DH graphs are \locallyequivalent to trees if and only if every inner node of their SST has at least one graph vertex attached to it~\cite{Bouchet1988Trees}.
The difficulty arises from the inner nodes with no graph vertices attached, which we call \emph{\junctions} (see Fig.~\ref{Fig:new_invariant_example}).
For SSTs with \junctions, the possible configurations can split into multiple orbits, and all previously classified DH families have at most one \junction. For star-shaped SSTs, in which a single \junction is adjacent to all other nodes, Connolly \textit{et al.}\ characterized the two orbits by rules on the configurations, argued through a case analysis of single \localcomps that these rules are preserved, and showed by counting that the two orbits exhaust the possible \configs on that SST~\cite{CNN2026}.

Our first main result is the classification of all DH graphs.
We show that the rules of Ref.~\cite{CNN2026} can be generalized: we define a single bit $\nu_b \in \{0,1\}$ at every \junction $b$ of every SST, computed from the \configs at $b$ and its neighbors, and prove that it is a general \localcomp invariant on every SST. We prove that these bits, together with the SST, form a complete invariant. We first show that two connected DH graphs on the same vertex set are \locallyequivalent if and only if they have the same SST and the same bit at every \junction (Theorem~\ref{thm:main}). We then show that each value of the bits is realized, and an SST with $\beta$ \junctions carries exactly $2^\beta$ orbits.

The proof of the classification is constructive and does not rely on counting: we define a normal form for each SST and choice of bits, and provide an explicit algorithm that transforms every DH graph into its normal form using \localcomps. The classification is also efficient.
\Localequivalence of DH graphs with $m$ edges is decided in $O(n+m)$ time, $O(n)$ on top of the split decomposition, compared with $O(n^4)$ in general~\cite{Bouchet1991}. We also provide an algorithm to compute the size of an orbit with $O(n)$ arithmetic operations on $O(n)$ bit integers, a task that is \#P-complete for circle graphs~\cite{DHW2020count}. For two equivalent graphs, the normal-form algorithm also returns an explicit sequence of $O(n)$ \localcomps between them in $O(n^2)$ time, and with it the local Clifford operation that maps one graph state to the other.

Our second main result is that for DH graph states the entanglement class is determined by bipartite entanglement alone. Beyond the one-ebit bipartitions, which fix the SST, one entanglement entropy per \junction suffices: the bit $\nu_b$ is the parity of the entanglement across a probe cut at $b$, a bipartition of the qubits read off from the SST (Theorem~\ref{thm:probe-cut}). Together with the \localcomp classification, this provides an independent proof that LU and LC equivalence coincide for DH graph states, since LU operations preserve the entanglement across every bipartition.
In graph-theoretic terms, this proves Bouchet's conjecture~\cite{Bouchet1990,FonDerFlaass1996} for DH graphs: a DH graph is \locallyequivalent to every graph with the same cut-rank function. The conjecture is false in general~\cite{FonDerFlaass1996} and was previously known to hold for pairs of bipartite graphs~\cite{Seymour1988,KimOum2024}.

The outline of this paper is as follows.
In Section~\ref{sec:intro_quantum_to_qasst}, we introduce the necessary concepts: the mapping of stabilizer states to graph states and of LC operations to \localcomps, and the canonical split decomposition of graphs.
In Section~\ref{sec:summary}, we summarize our results in detail and define the invariant. We then build up the classification step by step, starting in Section~\ref{sec:known-cases} with two known cases that illustrate the difficulties \junctions create. We then prove \localcomp invariance of the bits in Section~\ref{sec:invariant}, introduce the normal form and corresponding algorithm in Section~\ref{sec:normal-form}, and derive the classification and the orbit count in Section~\ref{sec:classification}.
Section~\ref{sec:entanglement} translates these results to entanglement classes.
Section~\ref{sec:conc} finally contains the conclusion and outlook.

\section{Local operations: stabilizer states to quotient-augmented strong split tree}
\label{sec:intro_quantum_to_qasst}
\subsection{Stabilizer states to graphs}
Stabilizer states are an important subclass of quantum states with applications throughout quantum science and technology. We introduce them following Ref.~\cite{HeinReview2006}. An $n$-qubit pure stabilizer state $\ket{\psi}$ is defined as the unique simultaneous $+1$ eigenstate of $n$ independent commuting elements of the Pauli group $\mathcal{P}_n$, i.e.\ the group generated by $n$-fold tensor products of Pauli operators. These stabilizer generators generate the full stabilizer group $\mathcal{S}$, such that
\begin{align}
    &P \ket{\psi} = \ket{\psi}, \quad \forall P\in \mathcal{S}.
\end{align}
Clifford operators are unitaries that map stabilizer states to stabilizer states. They are elements of the ($n$-qubit) Clifford group $\mathcal{C}_n=\{ U \in U(2^n) | UP U^\dagger \in \mathcal{P}_n \ \forall P\in \mathcal{P}_n\}$. The subgroup of local Cliffords (LC) contains those Clifford operators that can be written as $n$-fold tensor products of the one-qubit Clifford group $\mathcal{C}_1$. In the same spirit, the $n$-fold tensor products of one-qubit unitaries are called local unitaries (LU).
While Clifford unitaries always map stabilizer states to stabilizer states, this is not the case for general unitaries. However, for a given stabilizer state, there might exist unitary operators which are not Clifford and still map the state to a stabilizer state. This is why LU and LC equivalence can differ.

Graph states are a special family of stabilizer states. A graph state $\ket{G}$ is uniquely represented by a graph $G=(V,E)$ with vertices $V=\{1,\dots,n\}$ in correspondence with the qubits and edges $E$. The graph state $\ket{G}$ follows as
\begin{align}
    \ket{G} = \prod_{\{u,v\} \in E} \text{CZ}_{u,v} \ket{+}^{\otimes n},
\end{align}
where $\ket{+}= \frac{1}{\sqrt{2}} (\ket{0} +\ket{1})$ and $\text{CZ}_{u,v}$ is the controlled-$Z$ operator acting on qubits $u$ and $v$. This state is a stabilizer state with canonical generators $g_u=X_u \bigotimes_{v \in N_u} Z_v$, where we denote by $N_u$ the neighborhood of vertex $u$ in the graph and $X_u$ and $Z_v$ are Pauli operators acting on sites $u$ and $v$, respectively.

Graph states allow a graphical representation of stabilizer state entanglement since every stabilizer state is LC equivalent to a graph state~\cite{VdN2004graphical}. This mapping is however not unique, since any graph state LC equivalent to it can be used instead.
In stabilizer states, the von Neumann entanglement entropy and R\'enyi entropies of subsystem $A$ coincide~\cite{HEB2004,HeinReview2006}, and the bipartite entanglement for a graph state $\ket{G}$ corresponds to the cut-rank of $G$ along the same bipartition~$(A,B)$~\cite{Bouchet1987Digraph,OumSeymour2006,HEB2004},
\begin{align}
    S_A(\ket{G}) = \text{rank}_{\mathbb{F}_2}(\Gamma_{AB}),
\end{align}
where $\Gamma_{AB}$ is the off-diagonal part of the graph's adjacency matrix
\begin{align}
    \Gamma=\begin{pmatrix}
            \Gamma_{AA} & \Gamma_{AB} \\
            \Gamma_{AB}^T & \Gamma_{BB}
            \end{pmatrix},
\end{align}
and entanglement is counted in ebits. A bipartition thus carries one ebit exactly when at least one edge crosses it and every vertex of $A$ with a neighbor in $B$ is adjacent to every vertex of $B$ with a neighbor in $A$. Since entanglement is invariant under local unitaries, so is the cut-rank across every bipartition~\cite{HEB2004}.
The \emph{entanglement width}~\cite{VdNMiyake2006} of an $n$-qubit state is defined via subcubic trees $T$ whose nodes have at most three neighbors and whose $n$ leaves are the qubits. Deleting an edge $e$ of $T$ divides the qubits into a bipartition $(A_T^e,B_T^e)$, and
\begin{align}
    E_{\mathrm{wd}}(\ket{\psi}) = \min_T \max_{e\in T} S_{A_T^e}(\ket{\psi}).
\end{align}
For each tree the largest entanglement across any of its edges is counted, and the entanglement width is the minimum over all such trees.
For graphs, the rank-width is defined in the same way, with the cut-rank $\text{rank}_{\mathbb{F}_2}(\Gamma_{AB})$ in place of $S_A$~\cite[Sec.~6]{OumSeymour2006}. Since the two coincide for graph states, the entanglement width of $\ket{G}$ is the rank-width of $G$~\cite{VdNMiyake2006}.

\subsection{Local Cliffords to \localcomp}

All local Clifford operations map stabilizer states to stabilizer states, but only some map graph states to another graph state. All such LCs have a simple graphical representation on the level of the graph as a sequence of \emph{local complementations}. A \localcomp on vertex $u$, written as $G*u$, is defined by toggling all edges on the subgraph induced by the neighbors of $u$, i.e. adding an edge between two neighbors of $u$ if there was no edge present in $G$ or removing this edge if it was present in $G$. The LC realizing the \localcomp around vertex $u$ is~\cite{HEB2004,VdN2004graphical}
\begin{align}
    U_u(G) = e^{-i \frac{\pi}{4} X_u} \prod_{v \in N_u} e^{i \frac{\pi}{4} Z_v},
\end{align}
such that $U_u(G) \ket{G} = \ket{G*u}$.
Two graph states are LC equivalent if and only if their graphs are related by a sequence of \localcomps~\cite{VdN2004graphical}. Mapping stabilizer states to LC equivalent graph states therefore reduces the problem of characterizing LC equivalent stabilizer states to characterizing the equivalence of those graphs under \localcomps. \Localcomp defines an equivalence relation on graphs, and we call the resulting equivalence classes \textit{\localcomporbits}.

\subsection{Graphs to the quotient-augmented strong split tree}
\label{sec:graphs-qasst}
We use an alternative representation of graphs using their canonical \emph{split decomposition}, as introduced by Cunningham~\cite{Cunningham1982}, which will prove to be very useful for the analysis of \localcomps on graphs.
For graph states, this decomposition also describes how the state is assembled by fusing small GHZ-like states, as we explain in Section~\ref{sec:fusion}.

We first define some terms. The union of neighborhoods of a set of vertices $A$, without $A$ itself, is denoted $N_A=\left( \bigcup_{v \in A} N_v \right) \setminus A$. A \textit{split} of a connected graph is a bipartition of its vertex set $V=A \sqcup B$ with $|A|,|B| \geq 1$ such that every vertex in $N_A$ is connected to every vertex in $N_B$. $N_A$ and $N_B$ are the \textit{frontiers}; note that $N_A\subseteq B$ and $N_B\subseteq A$.
For a connected graph, the splits are therefore exactly the bipartitions across which the corresponding graph state carries one ebit~\cite{KimOum2024}. A split is trivial if $|A|=1$ or $|B|=1$. Two splits $(A,B)$ and $(C,D)$ \textit{cross} if all four intersections $A\cap C$, $A\cap D$, $B\cap C$, and $B\cap D$ are nonempty. A split is called \textit{strong} if there exists no other split that crosses it. Every trivial split is strong.
Complete graphs are called \textit{cliques} and denoted by $K$. A graph is called a \textit{star} when it has one center vertex connected to all other vertices, and no other edges. We denote a star with center $v$ by $S_v$. For stars and cliques, each bipartition is a split, and so they are called \textit{degenerate}. A graph with at least four vertices and containing no nontrivial splits is called \textit{prime}.

\begin{figure*}[t]
  \centering
  \scriptsize                      %
  \def\svgwidth{\textwidth}
  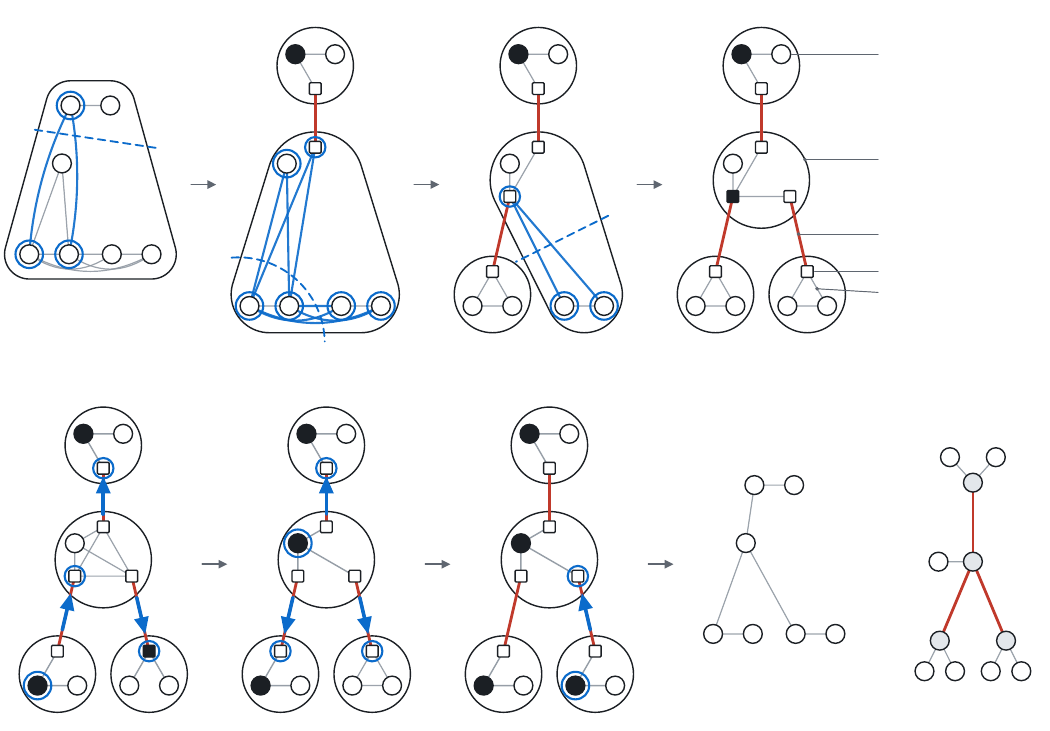
  \caption{Split decomposition and \localcomp waves of a DH graph $G$ with seven vertices. (a)--(d)~illustrate the construction of the QASST for the initial graph in (a). Each step decomposes the graph along one of the three nontrivial strong splits. The dashed line marks the split, the blue edges cross this split, and the ringed vertices are its frontiers. Each step splits a node, where two split vertices (squares) are added, joined by a tree edge (red), and each connected to the frontier on its side. The final QASST is shown in (d), where the center of each star is filled.
(e)--(g)~show the QASST after \localcomps at $3$, $7$ and $5$. The tree edges that the waves cross and the vertices at which they perform \localcomps within the quotient graphs are marked blue. The final QASST in (g) has graph-vertex-centered stars in each node. (h)~The final graph $G\ast3\ast7\ast5$ is a tree.
(i)~The SST with internal nodes (grey), i.e. the nodes of the QASST without the quotient graphs, and the graph vertices added as pendants. The SST is invariant under \localcomps and therefore the same for all QASSTs shown here. A \junction would have no attached graph vertex.}
  \label{Fig:QASST_and_local_complementation}
\end{figure*}

The split decomposition is a way to recursively decompose a graph into smaller quotient graphs~\cite{CunninghamEdmonds1980,Cunningham1982,Gioan2014}. The process is illustrated in the upper row of Fig.~\ref{Fig:QASST_and_local_complementation}. We start with a graph $G$ and perform the following:
\begin{enumerate}
    \item Whenever a quotient graph contains a nontrivial strong split $(A,B)$ with frontiers $N_A \subseteq B$ and $N_B \subseteq A$, we separate the graph along this split.
    \item One new \textit{split vertex} is added to each side, i.e. one for $A$ and one for $B$, and each split vertex is connected to all the vertices in the frontiers $N_B$ and $N_A$, respectively. The two sides now form separate quotient graphs, and a \textit{tree edge} is added between the two split vertices. Edges within each quotient graph are called \textit{internal} edges.
    \item The quotient graphs are decomposed recursively, until no quotient graph has a nontrivial strong split. Since we consider only nontrivial splits, each quotient graph has at least three vertices.
    The result is the unique \textit{canonical split decomposition}, independent of the order of the strong splits~\cite{Cunningham1982}. Its tree edges correspond exactly to the nontrivial strong splits of $G$. Each of its quotient graphs is either a prime, a star, or a clique~\cite{Cunningham1982,GioanPaul2012}. No two neighboring quotient graphs are cliques, and no tree edge joins the center of one star to a spoke of another, since such pairs would merge into a single larger clique or star~\cite{Gioan2014}.
\end{enumerate}

Thus, any split decomposition can be represented by a tree whose \textit{nodes} correspond to the quotient graphs and whose edges are the tree edges. Each quotient graph can contain both split vertices and graph vertices, i.e. vertices of the original graph, each of which ends in exactly one quotient graph. This canonical split decomposition can be computed in time $O(n+m)$~\cite{Dahlhaus2000,Charbit2012}, where $n$ is the number of vertices and $m$ is the number of edges.

The graph $G$ can be reconstructed from the split decomposition by contracting tree edges: the two corresponding split vertices are deleted, and all neighbors of one split vertex are connected to all neighbors of the other one, merging their quotient graphs. Adjacency of graph vertices in the original graph can also be read off directly: two graph vertices are adjacent in $G$ if and only if they are connected by an alternating path in this representation~\cite{AdlerKanteKwon2017}. An \textit{alternating} path between two vertices is a path that alternates between internal and tree edges.

We follow the notation of Ref.~\cite{CNN2026} and call the canonical split decomposition in the specific form described above the \emph{quotient-augmented strong split tree} QASST(G). The strong split tree SST(G) only records the shape of the decomposition, replacing each quotient graph by a simple node and adding the graph vertices it contained as pendants (or leaves) to this node (see Fig.~\ref{Fig:QASST_and_local_complementation}i). The QASST is therefore equivalent to the SST together with the \textit{\config $s$}, which maps each node $t$ to the quotient graph $Q_\tnode$ on its labeled vertex set $V_\tnode$ of graph vertices and split vertices corresponding to the tree edges. The neighbors of $v\in V_\tnode$ in $Q_\tnode$ are written as $N_{Q_\tnode}(v)$. We call nodes in the SST without any attached graph vertex \emph{\junctions}, and the other nodes \emph{\leafynodes} (as illustrated in Figs.~\ref{Fig:QASST_and_local_complementation}~and~\ref{Fig:new_invariant_example}).
When comparing the SSTs of two graphs, we identify their nodes as follows. \Aleafynode is identified by its graph vertices. \Ajunction $b$ has $\deg b \ge 3$ neighbors, and partitions the graph vertices into $\deg b$ parts. This partition uniquely identifies the \junction $b$. Two graphs on the same vertex set have the \emph{same SST} if their SSTs have the same nodes in this sense, joined by the same tree edges.

A graph is \emph{distance-hereditary} (DH) if the distance between any two vertices is the same in every connected induced subgraph that contains them~\cite{Howorka1977}. In terms of the split decomposition, a connected graph is DH if and only if every quotient graph of its QASST is a star or a clique~\cite{Bouchet1988Trees}.
Equivalently, DH graphs are exactly the graphs of rank-width at most one~\cite{Oum2005}, and since the cut-rank is the entanglement of the graph state, the rank-width of a graph equals the entanglement width of its graph state~\cite{VdNMiyake2006}. The DH graph states are therefore exactly the graph states of entanglement width at most one.

Since entanglement is invariant under LUs and every stabilizer state is LC equivalent to a graph state, a stabilizer state has entanglement width at most one exactly when it is LC equivalent to a DH graph state. Local complementation preserves the connected components of a graph, and so does LU equivalence, since the components are the parts between which the state carries no entanglement. For classification purposes, it therefore suffices to only consider connected DH graphs, whose graph states are \emph{fully entangled}, i.e.\ they are not a product across any bipartition. Examples include GHZ states, linear cluster states, and repeater graph states, but not two-dimensional cluster states, whose entanglement width grows with their size.

For DH graphs, the \config of each node simplifies to either a clique or a star with a choice of center. We define the three possible \textit{roles} of a vertex in such a quotient graph: star center ($\rsc$), star-spoke ($\rss$), and clique ($\stC$). We also speak of the role of one node toward another, by which we mean the role that the split vertex pointing to the other node has in the node's quotient graph. If $\tnode$ has role $\rsc$ toward a neighbor $\tnodeb$, i.e.\ it is the star centered at the split vertex pointing to $\tnodeb$, we say that $\tnode$ \emph{faces} $\tnodeb$. We call a tree edge \textit{compatible} if the two nodes it connects do not have the roles $\rsc-\rss$, $\rss-\rsc$ or $\stC - \stC$ toward each other. Compatible ($\checkmark$) and incompatible ($\times$) pairs of roles that the two ends of a tree edge present to each other are:
\begin{center}
\begin{tabular}{c|ccc}
           & $\stC$     & $\rsc$     & $\rss$ \\ \hline
    $\stC$ & $\times$   & \checkmark & \checkmark \\
    $\rsc$ & \checkmark & \checkmark & $\times$ \\
    $\rss$ & \checkmark & $\times$   & \checkmark
\end{tabular}\\[2pt]
\end{center}
A split decomposition into stars and cliques is canonical if and only if it only has compatible edges~\cite{Bouchet1988Trees}. Each incompatible edge can be joined, leading to larger stars or cliques. Such incompatible edges can hence not appear in the QASST. We will use throughout that, given the \config of one node, a neighboring node can only take one of two compatible roles toward it. Furthermore, there exists a one-to-one correspondence between DH graphs with a fixed SST and compatible \configs on that SST~\cite{Cunningham1982,Bouchet1988Trees,GioanPaul2012}.

\subsection{Graph states as fused GHZ states}
\label{sec:fusion}
The QASST also describes how a graph state can be assembled from smaller ones. Each quotient graph $Q_\tnode$ defines a graph state $\ket{Q_\tnode}$, with one qubit for each graph vertex and one auxiliary qubit for each split vertex of $\tnode$. Projecting the two auxiliary qubits of every tree edge onto $\ket{K_2}=CZ\ket{+}\ket{+}$ and removing them contracts the tree edge, so that~\cite{BrowneRudolph2005,LeeJeong2023,CNNBM2026}
\begin{equation}
    \ket{G}\;\propto\;\Big(\bigotimes_{\text{tree edges}}\bra{K_2}\Big)\Big(\bigotimes_{\text{nodes } \tnode}\ket{Q_\tnode}\Big).
\end{equation}
The QASST therefore can be seen as a recipe for preparing the graph state $\ket{G}$. Its nodes are the (smaller) states to prepare, and each tree edge is a fusion of two qubits. Up to local Pauli corrections, each projection is implemented by a Bell measurement of the two qubits after a Hadamard gate on one of them~\cite{BrowneRudolph2005,LeeJeong2023}. For DH graph states, the quotient graphs are stars and cliques, for which $\ket{Q_\tnode}$ is LC equivalent to a GHZ state~\cite{HeinReview2006}. A DH graph state is therefore a tree of GHZ-like states fused pairwise along its SST. Conversely, fusing star and clique graph states along any tree gives a DH graph state, whose SST is the fusion tree if all fused pairs are compatible~\cite{HammerMaffray1990,GioanPaul2012}. \Aleafynode keeps the qubits of its graph vertices, while all qubits of \ajunction are auxiliary and consumed by the fusions.

\subsection{\Localcomp on the QASST}
\label{sec:lc-qasst}

\Localcomps can also be studied on the level of the QASST.
We first fix some notation. Removing a tree edge $\{\tnode,\tnodeb\}$ splits the SST into two components. For the split vertex $v$ of $\tnode$ on this edge, the component containing $\tnodeb$ is the \emph{branch behind $v$}, or the branch of $\tnode$ toward $\tnodeb$.
Given a graph vertex $u$, a vertex \textit{represents} it if it either is $u$, or if it is a split vertex connected to $u$ on an alternating path that ends at the split vertex with a tree edge. Every quotient graph can have at most one representative, and if it does, it is the one whose branch contains $u$.

Under \localcomp $G*u$, the QASST changes by \textit{\alocalcomp wave}, a formulation given in Ref.~\cite{CNN2026}. It acts as follows:
\begin{enumerate}
    \item The wave starts at $u$. It does \localcomp within its quotient graph at $u$.
    \item The \localcomp wave then moves to all split vertices adjacent to $u$ in the quotient graph. Crossing their corresponding tree edges, the wave reaches their partner split vertices in the neighboring nodes, and does \localcomp within the quotient graph there.
    \item The wave moves on through the split vertices adjacent to these vertices in a recursive fashion.
\end{enumerate}

Since the wave travels along alternating paths, the vertices at which it performs \localcomp are exactly the representatives of $u$: every quotient graph containing a representative is replaced by the graph obtained by performing \localcomp on that representative, and all other quotient graphs stay unchanged. The resulting QASST is again the correct canonical split decomposition for the updated graph~\cite{Bouchet1988Trees}, and \localcomp cannot produce incompatible edges. The SST is invariant under \localcomps~\cite{Bouchet1987Reducing,CNN2026}, and only the \config of the QASST is updated. When analyzing the \localcomporbits we can therefore restrict ourselves to the action of \localcomps on the \configs. A few examples of such \localcomp waves are shown in the bottom row of Fig.~\ref{Fig:QASST_and_local_complementation}.

In terms of roles, the wave acts on the two ends of every tree edge it crosses as follows.
\begin{lemma}[Roles under a wave]
\label{lem:wave-roles}
Let the \localcomp wave of $G\ast u$ cross a tree edge, leaving one node through the split vertex $p$ and entering the neighboring node at the split vertex $q$.

Then the role of $q$, where the wave arrives, is swapped as $\stC\leftrightarrow\rsc$ and $\rss$ is left unchanged.
The role of $p$, where the wave leaves, is swapped as $\stC\leftrightarrow\rss$ and $\rsc$ is left unchanged.
The wave crosses each tree edge at most once, and the roles at the two ends of any tree edge it does not cross remain the same.
\end{lemma}
\begin{proof}
In every node it visits, the wave performs \localcomp at one vertex $v$, namely $u$ in the node of $u$ and the split vertex where it arrives in every other node. It then leaves the node through the split vertices adjacent to $v$.

\emph{The end $q$ where the wave arrives.} Here $v=q$, and the role switches are just the rule for \localcomp at $v$: a clique becomes the star centered at $v$, that star becomes a clique, and a star in which $v$ is a spoke stays unchanged.

\emph{The end $p$ that the wave leaves.} Here $p\neq v$, and $p$ is adjacent to $v$. If $p$ has role $\stC$, the node is a clique, and \localcomp at $v$ turns it into the star centered at $v$, where $p$ is a spoke. If $p$ has role $\rss$, its only neighbor is the center of the star, so $v$ is the center. \Localcomp at $v$ turns the star into a clique. If $p$ has role $\rsc$, all other vertices are spokes, so $v$ is a spoke, and \localcomp at a spoke leaves the star unchanged.

\emph{All other ends.} Since $v$ is not adjacent to itself, the wave never leaves a node through the split vertex where it arrived. It therefore never crosses back, and since the SST is a tree, it crosses every tree edge at most once. Now consider a tree edge that the wave does not cross.
A node at this edge that the wave does not visit stays unchanged. In a node at this edge that the wave does visit, the split vertex $w$ of the edge is neither $v$ nor adjacent to $v$, since otherwise the wave would cross the edge through $w$. Therefore $w$ must be a spoke of a star in which $v$ is also a spoke. \Localcomp at a spoke leaves the star unchanged, and with it the role of $w$.
\end{proof}

We use this kind of reasoning repeatedly throughout the paper. The advantage of using the QASST for DH graphs is that the reduced complexity of the graph is reflected in the low number of possible \configs for each node, which allows explicit case distinctions. While the \localcomp wave rule might seem like these waves move somewhat uncontrollably through the QASST, we discuss how to control them in various ways in Section~\ref{sec:controlling-waves}.
\section{Summary of results}
\label{sec:summary}

Now that we have the definitions, we give a summary of our results and how they are proven.
We present an entanglement (SLOCC) classification of stabilizer states of entanglement width at most one. This task reduces to classifying DH graph states, for which known results imply that SLOCC, LU and LC equivalence coincide~\cite{VdNMTNS2004,Hahn2026circle,Bouchet1988Trees}. The entanglement classes are therefore the LC classes or, equivalently, the \localcomporbits of all labeled DH graphs. %
Our main result is the complete classification of the \localcomporbits of labeled DH graphs (Sections~\ref{sec:invariant}--\ref{sec:classification}), which in turn yields the entanglement classification.
We first present graph-theoretic arguments, before translating these results to entanglement.

\summaryparagraph{The invariant.}
Since the SST is \localcomp invariant, the task is to classify the \localcomporbits of all compatible \configs on a given SST.
We define a single bit $\nu_b$ per \junction $b$ (Definition~\ref{def:nu}),
\begin{equation}\label{eq:summary:invariant}
    \nu_b=\sum_{t\sim b}\nubit{t}{b} \bmod 2,
\end{equation}
where $\nubit{t}{b}=1$ if $\role{t}{b}=\rss$, or if $b$ faces $t$ and $t$ is a clique. Otherwise, $\nubit{t}{b}=0$. We prove that $\nu_b$ is \alocalcomp invariant for every \junction of every SST (Theorem~\ref{thm:nu-invariant}). Each term only depends on the roles at one tree edge, so the bit is local and determined by the \configs of $b$ and its neighbors.
For a star-shaped SST, this can be reduced to a previous rule of Connolly \emph{et al.}~\cite{CNN2026}. For an SST with $\beta$ \junctions, these bits form the invariant vector $\nu\in\mathbb{F}_2^\beta$.

\summaryparagraph{Completeness and realizability.}
If two QASSTs are related by \localcomps, they therefore have the same SST and the same invariant vector. Two steps remain (Section~\ref{sec:normal-form}). \textit{Completeness} is the converse direction, and establishes that the orbits are described by the pair of SST and invariant vector. \textit{Realizability} is about whether for every SST with $\beta$ \junctions, all invariant vectors $\nu\in\mathbb{F}_2^\beta$ are realized by some compatible \config on the SST.
We show realizability by defining a normal form for every pair of SST and $\nu$, i.e.\ a compatible \config on the SST with invariant vector $\nu$ that serves as a canonical representative of its orbit (Definition~\ref{def:normal-form} and Proposition~\ref{prop:nf-properties}). Therefore, there are at least $2^\beta$ orbits on an SST.
Completeness is shown by proving that every QASST with a given SST and invariant vector $\nu$ is \locallyequivalent to the corresponding normal form, so there are no further obstructions (Theorem~\ref{thm:normal-form}).

\summaryparagraph{Normal form.}
By repeatedly using \localcomp waves, every QASST can be brought into a normal form. This normal form extends a previous construction by Bouchet~\cite{Bouchet1988Trees}, which applies in the absence of junctions and brings every node to a graph-vertex-centered star. Such nodes are unchanged by incoming waves (Section~\ref{sec:known-cases}). Our normal form keeps as much of this protection as possible, with the additional constraints that \junctions cannot be graph-vertex-centered stars and the invariants force some nodes to have other \configs.
The normal form algorithm roots the QASST and brings it to normal form from the root down. It repeatedly applies a single subroutine to a small unit cell, consisting of a node that is already in normal form and its children, and brings the children to their normal form \configs (Lemma~\ref{lem:unit-cell}). Some of the required \localcomps for this operation send waves into nodes that have already been fixed. We show that these waves can be arranged in pairs that cancel on all nodes already fixed. This follows from Theorem~\ref{thm:wave-cancellation-main}: if two waves enter a branch through the same tree edge, the second undoes the first on every node that can be reached without passing a node changed in between. Since the invariant is local, the invariant constraints can be taken care of within the unit cell. We provide an explicit algorithm that finds the corresponding sequence of $O(n)$ \localcomps in $O(n^2)$ time (Algorithm~\ref{alg:normal-form}).

\summaryparagraph{Structural classification and orbit sizes.}
We assemble these results into a full classification in Section~\ref{sec:classification} (Theorem~\ref{thm:main}). Each SST with $\beta$ \junctions carries exactly $2^\beta$ \localcomporbits, one for each $\nu\in\mathbb{F}_2^\beta$. \Localequivalence of two connected DH graphs on the same $n$ vertices is decided by comparing SSTs and invariant vectors in $O(n+m+m')$ time for graphs with $m$ and $m'$ edges, and in $O(n)$ time once their QASSTs are known. For graphs in the same orbit, the algorithm returns $O(n)$ \localcomps transforming one to the other in $O(n^2)$ time. Orbit sizes can be exponentially large, but because the orbits are fixed by the SST and local bits, they can be computed with $O(n)$ arithmetic operations on $O(n)$ bit integers by turning the problem into dynamic programming on a tree (Proposition~\ref{prop:orbit-size}). The same computation without enforcing the invariant constraints counts all DH graphs with a given SST.

\summaryparagraph{Invariant bits from bipartite entanglement.}
It is known that the SST is determined by the one-ebit bipartitions of the graph state with at least two qubits on each side, which are the nontrivial splits of the graph~\cite{Cunningham1982,KimOum2024} (Section~\ref{sec:graphs-qasst}). We show that the invariant bits also follow from bipartite entanglement: $\nu_b$ is the parity of the entanglement entropy, or cut-rank, across a so-called probe cut $A$ at $b$ (Section~\ref{sec:probe-cuts}). For each neighbor $t$ of $b$ in the SST, choose any edge at $t$ other than the one to $b$, and take all graph vertices behind it (a single qubit if the edge leads to a graph vertex of $t$, otherwise a whole branch). The union $A$ of these sets is a probe cut at $b$ (Definition~\ref{def:probe-cut}). Every choice of edges gives a probe cut, so there are always multiple, but which sets are probe cuts depends only on the SST. For a \junction $b$ with $k$ neighbors, we prove that every probe cut has $S_A\in\{k-1,k\}$ and (Theorem~\ref{thm:probe-cut})
\begin{equation}
    \nu_b = S_A \bmod 2.
\end{equation}

\summaryparagraph{Entanglement classification.}
For stabilizer states of entanglement width at most one, SLOCC, LU and LC equivalence are known to coincide~\cite{VdNMTNS2004,Hahn2026circle,Bouchet1988Trees}, so the classification of the orbits is an entanglement classification of these states. The class of a given state can be found by mapping it to a DH graph state with LC operations and reading off the SST and $\nu$ of its graph.
With the probe cuts, we can also state the classification entirely in terms of entanglement (Theorem~\ref{thm:entanglement-classification}). Consider two stabilizer states, each LC equivalent to a connected DH graph state on the same $n \geq 3$ qubits. They are SLOCC equivalent if and only if they have the same SST and the same probe-cut entanglement at every \junction or, equivalently, they have the same entanglement across every bipartition. The entanglement class is thus determined by bipartite entanglement alone. For a given SST with $\beta$ \junctions, there are $2^\beta$ entanglement classes, which are labeled by the probe-cut parities. The number of graph states in a class depends only on the SST and the probe-cut parities, and is computed with $O(n)$ arithmetic operations (Proposition~\ref{prop:orbit-size}). Disconnected states are also included in the classification by treating them componentwise (Remark~\ref{rem:disconnected-ent}).
Applied to graph state representatives, the normal form algorithm also gives the local Clifford operation between two equivalent states in $O(n^2)$ time. Since entropies are LU invariant, so are the SST and the bits. With Theorem~\ref{thm:main}, this gives an independent proof that LU and LC equivalence coincide for DH graph states.

\summaryparagraph{Bouchet's conjecture for DH graphs.}
Since the entanglement entropy of a graph state is the cut-rank of its graph, the statement that bipartite entanglement determines the class has a purely graph-theoretic form. It proves Bouchet's conjecture~\cite{Bouchet1990,FonDerFlaass1996} for DH graphs: a DH graph $G$ is \locallyequivalent to any graph $H$ on the same vertex set with the same cut-rank function (Corollary~\ref{cor:bouchet-dh}). Beyond the SST, only one cut-rank per junction suffices. The conjecture is false in general~\cite{FonDerFlaass1996} and was previously only known to hold for small graphs up to $8$ vertices~\cite{KimOum2024} and for bipartite graphs~\cite{Seymour1988,KimOum2024}.

\summaryparagraph{Numerical illustration.}
We numerically verified many of the results with a reference Python implementation~\cite{HallerCode2026}, which additionally serves to illustrate the various constructions and algorithms introduced throughout this work. For all connected DH graphs on up to $7$ vertices, we generated the orbits by brute force \localcomps. We then built the QASSTs and checked that the orbits are exactly those labeled by the SST and invariant vector (Theorem~\ref{thm:main}), that our counts agree with the orbit sizes (Proposition~\ref{prop:orbit-size}), and that the algorithm reaches the correct normal form from every graph (Theorem~\ref{thm:normal-form}).
Since SSTs on up to $7$ vertices have at most one \junction, we also tested by brute force on random SSTs with up to five \junctions that there are exactly $2^\beta$ orbits. On random SSTs with thousands of vertices, we verified that $\nu$ remains invariant along random \localcomps, that the algorithm maps pairs of random graphs with the same SST and invariant vector to the same normal form, and that every tested probe-cut entanglement has parity $\nu_b$.
This code also generates orbit sizes for generic DH graphs. We obtain the orbit sizes listed in the database of Adcock \textit{et al.}~\cite{Adcock2020} for DH orbits up to $8$ vertices, and our numerically obtained orbit sizes reproduce the closed formulas of Connolly \textit{et al.}~\cite{CNN2026} for large examples.
The code additionally illustrates how the entanglement across bipartitions alone recovers the SST, the invariant $\nu_b$ of every \junction (Theorem~\ref{thm:probe-cut}), and the orbit itself (Theorem~\ref{thm:entanglement-classification}).

\section{Two known cases}
\label{sec:known-cases}
We first illustrate our results by considering DH graphs with either no \junctions or one \junction, for which our construction reproduces known classifications. For an SST with no \junctions, all \configs were known to lie in a single orbit~\cite{Bouchet1988Trees}, and for the star-shaped SST with one \junction, Connolly \textit{et al.}\ showed that there are two orbits~\cite{CNN2026}. These results reflect that in these cases the invariant corresponds to no bits (no \junctions) and a single bit (one \junction). Through these examples, we introduce a few concepts which we need for the normal form algorithm in Section~\ref{sec:normal-form}.

\begin{figure*}[t]
  \centering
  \scriptsize                      %
  \def\svgwidth{\textwidth}
  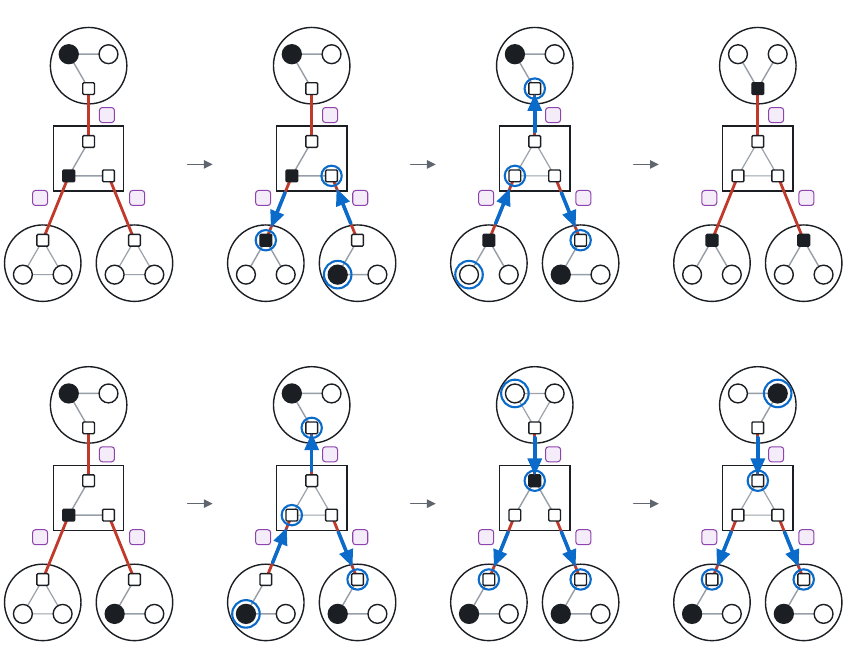
  \caption{The two \localcomporbits on the smallest SST with \ajunction. The \junction $b$ (square node) is connected to three \leafynodes, $\tnode_{1,2}$, $\tnode_{3,4}$ and $\tnode_{5,6}$. The purple labels are the bits $\nubit{\tnode}{b}$ of Definition~\ref{def:nu}, and $\nu_b$ is their sum modulo $2$. (a) Initial QASST, with $b$ a star facing $t_{3,4}$. (b)~The nodes that the star in $b$ does not face can still be brought to the graph-vertex-centered star (here $t_{5,6}$ by $*5$). Waves reaching $b$ at a spoke are funneled into $t_{3,4}$ and leave $b$ unchanged. The same does not work for $t_{3,4}$, which would require \alocalcomp from the other nodes. (c)~$*3$ sends a wave into $b$'s center and turns it into a clique. An even number of nodes have role $\rss$ towards $b$. (d)~$*1 *5  *1$ leaves $b$ a clique but flips the role of $t_{1,2}$ and $t_{5,6}$ towards it from $\rss$ to $\rsc$. The parity of nodes with role $\rss$ towards $b$ is still even. This is the QASST of the graph $K_{2,2,2}$.
  (e)~The QASST of (a) with the role of $\tnode_{5,6}$ changed by hand. (f)~As in (c), \localcomp at $3$ turns $b$ into a clique, which gives the QASST of the graph $R_3$. An odd number of neighbors now have role $\rss$ towards $b$. (g)--(h)~Switching the center of $\tnode_{1,2}$ by \localcomps at $1$ and $2$. The second wave takes the same path as the first and undoes its changes outside $\tnode_{1,2}$.}
  \label{Fig:new_invariant_example}
\end{figure*}

\subsection{Classification for SSTs with no junctions}
 Bouchet found that a DH graph is \locallyequivalent to a tree if and only if every node of its QASST is \aleafynode, and a connected DH graph is a tree if and only if its QASST has graph-vertex-centered stars in each node~\cite{Bouchet1988Trees}. He proposed an algorithm that finds the \localcomps to this form, which is illustrated in the bottom row of Fig.~\ref{Fig:QASST_and_local_complementation}.

 For an isolated node with no neighbors, any \config can be reached by \localcomps at its graph vertices. From Lemma~\ref{lem:wave-roles}, we know that to transform any star to a clique, we can perform \localcomp at the current center. To reach any star, we can then perform \localcomp on the desired center.
 In a QASST with multiple nodes, two problems arise. One cannot perform \localcomp at a split vertex directly, and waves created while fixing one node might change nodes that have earlier been brought into the desired \config. In DH graphs whose QASST has only \leafynodes, both were solved in Ref.~\cite{Bouchet1988Trees}.

 For the first, if we want to perform \localcomp at a split vertex, we can send in a \localcomp wave through this split vertex from its neighbor. For example, in Fig.~\ref{Fig:QASST_and_local_complementation}d), $\tnode_7$ is a star facing $\tnode_{3,4}$. If we want to center it at $7$, we first must turn it into a clique with a wave entering through its center. Since $\tnode_7$ has role $\rsc$ toward $\tnode_{3,4}$, compatibility forces $\tnode_{3,4}$ to have role $\stC$ or $\rsc$ toward $\tnode_7$. Its split vertex is therefore adjacent to every graph vertex of $\tnode_{3,4}$. \Localcomp at any of them leads to such a wave (e.g.\ on $3$ as in Fig.~\ref{Fig:QASST_and_local_complementation}e). Lemma~\ref{lem:delivery} shows how to find such a graph vertex for every split vertex of every QASST.

The second problem, where performing \localcomp to bring a node into the normal form undoes the normal form of other nodes, disappears for our target \config where every node is a graph-vertex-centered star. Such a graph-vertex-centered star has role $\rss$ towards all neighbors. Any incoming wave necessarily enters this node at a spoke, whose only neighbor is the graph vertex. It therefore leaves the \config unchanged, and does not travel on to any neighbor. We call this the \emph{\blockingform} of a node, and it is protected from \localcomps in other nodes. For example, the wave produced at $5$ is absorbed in $\tnode_7$ in Fig.~\ref{Fig:QASST_and_local_complementation}g). The only way a node in \blockingform could change again is if fixing a neighbor required \alocalcomp wave starting from this node. Since the role $\rsc$ of that neighbor toward the node is incompatible with the role $\rss$, this does not happen. Fixing the nodes, i.e. bringing them into their local \blockingform, one by one along the tree, starting from a node with a single neighbor, therefore brings the whole QASST to \blockingform. This is illustrated in the bottom row of Fig.~\ref{Fig:QASST_and_local_complementation}.

\Junctions break both arguments. Since they have no graph vertices, they cannot be brought to \blockingform and cannot start waves.

\subsection{One \junction}
\label{sec:one-junction}

The smallest SST with \ajunction has a single \junction $b$, with the three \leafynodes $\tnode_{1,2}$, $\tnode_{3,4}$ and $\tnode_{5,6}$ with two graph vertices each as neighbors. It is obtained from Fig.~\ref{Fig:QASST_and_local_complementation}a) by removing graph vertex $7$, and its QASST is shown in Fig.~\ref{Fig:new_invariant_example}a). Connolly \textit{et al.}~\cite{CNN2026} determined its two orbits, which correspond to those of the complete tripartite graph $K_{2,2,2}$ (Fig.~\ref{Fig:new_invariant_example}d) and of the repeater graph $R_3$ (Fig.~\ref{Fig:new_invariant_example}f). We now motivate this result in the language of roles and waves, which highlights the changes when \ajunction is present.

Since the junction $b$ has no graph vertex, it can never be in \blockingform. Whenever it is a star, it faces one of its neighbors. The other two neighbors can be fixed as before: for example, in Fig.~\ref{Fig:new_invariant_example}b), \localcomp at $5$ fixes $\tnode_{5,6}$ and its wave enters $b$ at a spoke and leaves it unchanged. The \localcomp wave only moves into the neighbor that $b$ faces, here $\tnode_{3,4}$. However, that neighbor cannot be fixed the same way, since moving its center off the split vertex facing $b$ requires sending a wave through $b$, originating from a neighbor that was already fixed.

What compatible \configs can be reached from here? A \config that treats all three neighbors the same is the clique at $b$. Any graph vertex of the neighbor that $b$ faces is adjacent to the split vertex toward $b$, so \localcomp there sends a wave into $b$ through its center and turns $b$ into a clique (Fig.~\ref{Fig:new_invariant_example}c).
Every neighbor has role $\rsc$ or $\rss$ toward $b$. For role $\rss$, the center can be switched between the two graph vertices by \localcomps, first on the current and then on the new center. Both waves take exactly the same path, and the second wave reverses all changes made by the first one (Fig.~\ref{Fig:new_invariant_example}f to h). This wave cancellation is no coincidence, but rather a special case of a general technical result that we prove in Section~\ref{sec:controlling-waves}. Fixing $b$ to be a clique, the remaining freedom is therefore a binary choice for the role for each neighbor, $\rsc$ or $\rss$.

These roles can be flipped in pairs. \Localcomps at a graph vertex of one neighbor, then at one of a second neighbor, then again at the same vertex of the first, flip the roles of both, while $b$ stays a clique and the third neighbor is unchanged. For a neighbor with role $\rss$, the chosen vertex must be the center of its star. The sequence $1,5,1$ in Fig.~\ref{Fig:new_invariant_example}d) flips $\tnode_{1,2}$ and $\tnode_{5,6}$ and leads to the complete tripartite graph $K_{2,2,2}$.
Connolly \textit{et al.}\ showed for this specific star-shaped SST that it is not possible to flip a single role. \Localcomps that keep $b$ a clique preserve the parity of the number of neighbors with role $\rss$ toward $b$. This parity is even in Figs.~\ref{Fig:new_invariant_example}c) and d).
Changing one role by hand (Fig.~\ref{Fig:new_invariant_example}e) and returning to the clique at $b$ leads to the repeater graph $R_3$ (Fig.~\ref{Fig:new_invariant_example}f) with an odd number of roles $\rss$. Again, only pair flips are available, and the parity is preserved. The change of parity we introduced by changing one role by hand is not possible with \localcomps.

Connolly \textit{et al.}\ showed that these are the only two orbits on this SST, and described them by rules on the \configs. A graph lies in the orbit of $K_{2,2,2}$ if and only if one of the following holds: $b$ is a clique and an even number of its neighbors have role $\rss$ toward $b$; $b$ is the star facing a neighbor that is itself the star facing $b$, and an even number of the other neighbors have role $\rss$; or $b$ is the star facing a neighbor that is a clique, and an odd number of the other neighbors have role $\rss$. Otherwise it lies in the orbit of $R_3$. In each rule, $b$ and two of its neighbors fix the role of the third, which is the obstruction to fixing the last neighbor found above. In Fig.~\ref{Fig:new_invariant_example}, the top and bottom rows lie in different orbits.

Overall, \ajunction brings three new problems. First, \localcomp at a split vertex might have to be delivered from nodes further away. Second, not every node can reach the \blockingform, so some nodes remain `unprotected' against waves from other nodes. Finally, not every compatible \config is reachable. We formalize this obstruction by identifying an invariant for every \junction in Section~\ref{sec:invariant}, and address the first two in Section~\ref{sec:normal-form}.

\section{\Localcomp invariant}
\label{sec:invariant}

\subsection{The invariant}
\label{sec:rules-to-bits}
For the star-shaped SST in Section~\ref{sec:one-junction}, the rule of Connolly \textit{et al.}~\cite{CNN2026} had three cases, depending on the \config of $b$. %
We here recast this rule and find that it describes \alocalcomp invariant that is defined for any \junction, not just the star-shaped SST they consider.
First, notice that the three cases can be summarized as a single parity
\begin{multline*}
    \bigl( \#\{t\sim b:\ \role{t}{b}=\rss\}\\
    +\,[\,b \text{ is a star facing a clique}\,] \bigr) \bmod 2,
\end{multline*}
which, for this example, is $0$ on the orbit of $K_{2,2,2}$ and $1$ on the orbit of $R_3$. If $b$ is a clique, the second term vanishes, and we recover the first rule. If $b$ is the star facing a neighbor $t$, then $t$ has role $\rsc$ or $\stC$ toward $b$ and does not enter the first term. The second term is $0$ if $t$ is the star facing $b$ and $1$ if $t$ is a clique. This term accounts for the even count of the other neighbors in the second rule and the odd count in the third.

Both terms are conditions on the roles at the edges of the junction $b$. The first counts the neighbors $t$ with $\role{t}{b}=\rss$. The second is a property of a single edge, the one between $b$ and the neighbor it faces: $\role{b}{t}=\rsc$ and $\role{t}{b}=\stC$. Attributing this term to that neighbor turns the parity into a sum over the neighbors of $b$. Note that nothing in this expression refers to the particular SST. We now define it for every \junction of every SST, including \junctions whose neighbors carry further subtrees or are \junctions themselves.

\begin{definition}[The invariant]
\label{def:nu}
For \ajunction $b$ define
\begin{align}
    \nu_b \;=\; \sum_{t \sim b} \nubit{t}{b} \bmod 2,
\end{align}
where $t$ runs over all neighboring nodes and
\begin{align*}
    \nubit{t}{b} = \begin{cases}
                        1 & \text{if } \role{t}{b}=\rss \\
                           & \text{ or } [\role{b}{t}=\rsc \text{ and } \role{t}{b}=\stC] \\
                        0 & \text{otherwise.}
                     \end{cases}
\end{align*}
This contribution per neighbor is edge local: it depends on the edge $\{b,t\}$ alone, through the pair of roles its two ends present toward each other.
Written out explicitly, $\nu_b$ counts the neighbors with role $\rss$ toward $b$, plus one if $b$ is a star whose center faces a neighbor that is a clique, modulo $2$.
\end{definition}
This parity is illustrated in Fig.~\ref{Fig:new_invariant_example}: the bits are the purple labels, and $\nu_b$ is $0$ on the top row and $1$ on the bottom row. On this SST, Definition~\ref{def:nu} is the rule of Connolly \textit{et al.}\ in a different notation. On a general SST, its invariance has to be proved, since waves can reach $b$ from far away and the neighbors of $b$ can be \junctions themselves. We do this in Section~\ref{sec:invariance_proof}. There we also show why this parity is only an invariant for \junctions, and not for \leafynodes. In essence, \junctions hold no graph vertices, and so no \localcomp wave can originate in them. Under a wave passing through the \junction, the bits change in coordinated ways that leave the parity unchanged.

Before moving on, notice that when the \config of $b$ is given, the two compatible roles a neighbor can take towards $b$ give the two possible values for its bit.

\begin{lemma}[Two compatible roles and their bits]
\label{lem:two-roles}
    Let $b$ be a node with neighbor $t$. Given the \config of $b$, exactly two
    values of $\role{t}{b}$ are compatible. Both roles can be realized by \aconfig on $t$, and their bits $\nubit{t}{b}$ are as follows:
    \begin{center}
    \begin{tabular}{c|c|c}
        $\role{b}{t}$ & compatible $\role{t}{b}$ & $\nubit{t}{b}$ \\\hline
        $\stC$  & $\rsc$ & $0$ \\
                & $\rss$ & $1$ \\\hline
        $\rsc$  & $\rsc$ & $0$ \\
                & $\stC$ & $1$ \\\hline
        $\rss$  & $\stC$ & $0$ \\
                & $\rss$ & $1$
    \end{tabular}
    \end{center}
    In particular, one of the two roles has $\nubit{t}{b}=0$ and one $\nubit{t}{b}=1$. With the \config of $b$ and the \configs of
    all neighbors other than $t$ held fixed, the two compatible roles of $t$ toward $b$ give \emph{different} values of $\nu_b$.
\end{lemma}
\begin{proof}
    The compatible roles are the two that do not form one of the forbidden pairs $\rsc$--$\rss$ and $\stC$--$\stC$ with $\role{b}{t}$. Each is realized on $t$ by a clique, by a star centered at the split vertex facing $b$, or by a star centered at another vertex of $t$. The bits are read off Definition~\ref{def:nu}, and the bits of all other neighbors do not depend on $t$.
\end{proof}

\subsection{Proof of invariance for \junctions}
\label{sec:invariance_proof}

We now show that $\nu_b$ does not change under \localcomp, at every \junction of every SST. We first split each bit into a part that depends only symmetrically on the roles at that edge and a part that depends only on $b$.
\begin{definition}[Type of an edge]
\label{def:edge-type}
The \emph{type} of a tree edge $\{b,t\}$ is $\edgetype{b}{t}=1$ if the two roles that its ends present to each other are $\stC$ and $\rss$, or both $\rsc$, and $\edgetype{b}{t}=0$ if they are $\stC$ and $\rsc$, or both $\rss$. The type does not depend on the order of the two ends, $\edgetype{b}{t}=\edgetype{t}{b}$.
\end{definition}

\begin{lemma}[Type and bit of an edge]
\label{lem:edge-type}
Under \localcomp at a graph vertex $u$, the type of a tree edge flips if the wave crosses the edge, and stays the same otherwise. For a node $b$ and a neighbor $t$,
\begin{align}
    \nubit{t}{b}=\bigl( \edgetype{t}{b}+[b \text{ is a star}] \bigr) \bmod 2 .
\end{align}
\end{lemma}
\begin{proof}
If the wave does not cross the edge, its two ends keep their roles by Lemma~\ref{lem:wave-roles}. If it crosses the edge, we write the roles of the two split vertices as a pair (end the wave leaves, end the wave arrives at). By Lemma~\ref{lem:wave-roles}, the first role swaps $\stC\leftrightarrow\rss$ and keeps $\rsc$, whereas the second swaps $\stC\leftrightarrow\rsc$ and keeps $\rss$. The compatible pairs therefore change as
\begin{align*}
    (\stC,\rsc) &\leftrightarrow (\rss,\stC),\\
    (\rsc,\stC) &\leftrightarrow (\rsc,\rsc),\\
    (\rss,\rss) &\leftrightarrow (\stC,\rss),
\end{align*}
and in each line the left pair has type $0$ and the right pair type $1$. These types can be directly checked from Definitions~\ref{def:nu} and~\ref{def:edge-type} on the six cases of Lemma~\ref{lem:two-roles}. If $b$ is a clique, $t$ has role $\rsc$ or $\rss$ toward it, with bits $0,1$ and types $0,1$. If $b$ is a star, the pairs $(\rsc,\rsc)$, $(\rsc,\stC)$, $(\rss,\stC)$, $(\rss,\rss)$ of roles of $b$ and $t$ have bits $0,1,0,1$ and types $1,0,1,0$.
\end{proof}

\begin{theorem}[Invariance of $\nu$]
\label{thm:nu-invariant}
For every \junction $b$ and every graph vertex $u$, the value $\nu_b$ is invariant under \localcomp at $u$.
\end{theorem}

\begin{proof}
By Lemma~\ref{lem:edge-type}, $\nubit{t}{b}=\bigl( \edgetype{t}{b}+[b \text{ is a star}] \bigr) \bmod 2$, and the type flips exactly on the edges that the wave crosses. By Lemma~\ref{lem:wave-roles}, the wave crosses every tree edge at most once. Since $b$ is \ajunction, the wave cannot start in $b$. If it does not enter $b$, the \config of $b$ does not change, and none of its edges is crossed, so all bits at $b$ stay the same. Otherwise the wave enters $b$ from the unique neighbor $j$ whose branch contains $u$.

If $b$ is a clique or the star facing $j$, the wave switches $b$ between the two and leaves through all edges except the one to $j$. It crosses every edge at $b$, so every type flips, and $[b\text{ is a star}]$ flips as well. All bits at $b$ are unchanged, and so is $\nu_b$.

If $b$ is the star facing a neighbor $t\neq j$, the wave arrives at a spoke, leaves $b$ unchanged, and exits only through the center into $t$. It crosses exactly the edges to $j$ and $t$, so exactly the two bits $\nubit{j}{b}$ and $\nubit{t}{b}$ flip, and $\nu_b$ is again unchanged. Fig.~\ref{Fig:new_invariant_example}a) to b) shows this case.
\end{proof}

\begin{remark}[Why \junctions]
\label{rem:why-junctions}
The proof uses that $b$ holds no graph vertex in one place only: no wave starts at $b$. Every wave that changes $b$ enters through one of its edges, and then either switches $b$ and crosses all of its edges, or leaves $b$ unchanged and crosses exactly two. At \aleafynode $t$, this fails. A wave can start at a graph vertex of $t$, and if $t$ is a star centered at a split vertex, \localcomp at one of its spokes leaves $t$ unchanged and sends a wave through the center alone. It crosses a single edge of $t$ and flips the type of that edge only. The corresponding sum of bits at $t$ therefore changes, and no invariant is attached to \leafynodes. This matches Bouchet's result that an SST without \junctions carries a single orbit (Section~\ref{sec:known-cases}).
\end{remark}

\begin{corollary}
\label{cor:nu-lc-invariant}
Let the SST of $G$ have $\beta$ \junctions. The \emph{invariant vector} $\nu=(\nu_b)_b\in\mathbb{F}_2^\beta$, with one entry for every \junction $b$, is invariant under every \localcomp of $G$, hence constant on \localcomporbits.
\end{corollary}
The entries are indexed by the \junctions themselves, so the invariant vectors of two graphs with the same SST are compared \junction by \junction. Any fixed labeling of the \junctions by $1,\dots,\beta$ identifies them with vectors in $\mathbb{F}_2^\beta$.
For the SST of Section~\ref{sec:one-junction}, the corollary recovers that the two rows of Fig.~\ref{Fig:new_invariant_example} lie in different orbits.

This is however only half of the story. While we know from Ref.~\cite{CNN2026} that there are exactly those two orbits for this SST, this is not implied by the invariance of $\nu$. We have only shown that if there exist two QASSTs with different values of the invariant, then they cannot be in the same \localcomporbit. We have not yet shown that for each invariant vector, there actually exists a QASST realizing it on the given SST. We have also not shown that the invariant is \textit{complete}, i.e. that two QASSTs with the same SST and the same invariant vector are related by a sequence of \localcomps and hence in the same \localcomporbit. We establish both in the next section.

We note that in the previous example, the two orbits can also be distinguished physically by considering their corresponding graph states. Take one qubit from each \leafynode, e.g.\ $A=\{1,3,5\}$. All graph states in the orbit of Fig.~\ref{Fig:new_invariant_example}a)--d) carry $S_A=2$ ebits across this cut, all in the orbit of e)--h) carry $S_A=3$. These entropies are invariant even under all local unitaries. This connection will turn out to be much more general, and we come back to it in Section~\ref{sec:entanglement}, which provides a second, independent proof of the theorem: $\nu_b$ is the parity of the entanglement across a single bipartition that is determined by the SST around $b$.
\section{Completeness: the normal form}
\label{sec:normal-form}
To prove the completeness of the invariant, we need to show that any two graphs with the same SST and invariant vector can be transformed into each other using \localcomps. We construct a unique normal form for each invariant vector, which is a compatible \config realizing this invariant. We then prove that any graph with the same SST and invariant vector can reach this normal form using only \localcomps. The proof is constructive and provides the sequence of $O(n)$ \localcomps in $O(n^2)$ time on top of the QASST. We first motivate and define the normal form, and then show how \localcomp waves can be systematically controlled, forming the base of our algorithm.

\subsection{Normal form}
As in the transformation to a tree in Section~\ref{sec:known-cases}, we aim to bring the nodes into a target \config one by one, while protecting the nodes fixed earlier. The normal form is chosen to overcome two problems mentioned in Section~\ref{sec:known-cases}: \junctions have no \blockingform, and there are obstructions to reaching some \configs due to the invariant. We first revisit those in more detail.

\subsubsection{Steering waves}
The blocking form, i.e.\ the graph-vertex-centered star, is a convenient \config for two reasons: it is unchanged by any \localcomp wave and also prevents this wave from reaching other neighbors. For a \junction, no such \config exists. However, one can achieve a slightly less powerful version of both properties. For a given \junction, we can choose the star pointing toward a selected branch, which we keep unfixed for the moment. This star is then unchanged by any \localcomp in all the other branches, since any wave reaching the junction hits it at a spoke. While such a \junction cannot block incoming waves, it acts as a `funnel', directing all incoming waves from the other branches into the single branch that the star center points at. In this way, it protects all other branches from each other. An example is shown in Fig.~\ref{Fig:new_invariant_example}b).

The hope is that we can fix all other branches into desired \configs while only disturbing the single unfixed branch, dealing with it later. This works only if fixing the neighbors of the \junction in those branches only requires \localcomps on graph vertices within their branch. A wave entering such a neighbor from the \junction would have to come via the center of the star, i.e. from the unfixed branch, and would change the \junction's \config to a clique and send waves into all branches. Compatibility rules this out for every neighbor at a spoke of the \junction: the neighbor cannot face the \junction, and we show that the vertices at which it needs \localcomps can be reached from its own subtree in Lemma~\ref{lem:from-below}. This is a generalization of the argument in the transformation to a tree in Section~\ref{sec:known-cases}.

Whenever possible, we want to prepare the nodes in these two \configs: the \blockingform for \leafynodes and the funnel for \junctions. Two things prevent this for the neighbor in the unfixed branch (which the \junction faces). First, compatibility forbids this neighbor from being in \blockingform, since that would join one of its spokes to the center of the \junction, see $\tnode_{3,4}$ in Fig.~\ref{Fig:new_invariant_example}a),b), and e). Second, after fixing all except one neighbor of the \junction, the role of the last neighbor can not be chosen freely but is rather \textit{\pinned} by the invariant, a notion which we now formalize.

\begin{corollary}[\Pinned node]
\label{cor:last_branch_pinned}
    Let $b$ be \ajunction and $\tnode$ a neighbor of $b$, and fix the \configs of $b$ and of all other neighbors of $b$. Then each value of $\nu_b$ is realized by exactly one role $\role{\tnode}{b}$ compatible with the \config of $b$. We say that this role is \emph{\pinned} by $\nu_b$.
\end{corollary}
\begin{proof}
The bits of the other neighbors are determined by the given \configs, and by Lemma~\ref{lem:two-roles} the two compatible roles of $\tnode$ have different bits.
\end{proof}
We can use this obstruction to define the normal form.
Since $\nu_b$ is invariant, the \localcomp waves funneled into the last unfixed branch while fixing the \configs of all other neighbors necessarily realize the correct role of the last neighbor towards $b$. The normal form therefore assigns the last neighbor the role \pinned by the invariant, rather than a fixed \config.

\subsubsection{Normal form definition}
We now combine these ideas into the definition of the normal form, which we define recursively. We root the QASST at one node and also define an order for the children of each node. We then assign the \configs from top to bottom.

The precise rooting and order of the children are irrelevant: it only matters that they are chosen in a unique way that depends only on the SST, not on the \config on top of it. We define the \textit{normal rooting} as the one that picks as the root the node with the lowest-index graph vertex, and then orders the children by the lowest-index graph vertex occurring in their subtree. This is well defined. The subtree of each child contains a node without children, whose vertices other than the one facing its parent are graph vertices, so the lowest index exists. The subtrees of different children are disjoint, so these indices are distinct and order the children strictly. Since the root holds a graph vertex, every \junction has a parent, and since all of its at least three vertices are split vertices, it has at least two children.

Given a rooting, we next define the roles of nodes toward their parent. This does not fully determine the \config. For roles $\stC$ and $\rsc$ it does, but $\rss$ leaves the choice of center among all vertices except the split vertex facing the parent. For this case, we choose the \textit{star normal form}: a star centered at the lowest-index graph vertex for \leafynodes and at the split vertex facing the leftmost child for \junctions. We call the center of a node $\tnode$ in star normal form the \emph{\anchor} $\anchorof{\tnode}$. The star normal form for $\tnode$ is therefore the star centered at $\anchorof{\tnode}$.

Overall, we call the clique, the star facing the parent, and the star normal form the \textit{role normal forms} of the roles $\stC$, $\rsc$ and $\rss$. The root has no parent and its role normal form is defined to be the star normal form. For \junctions, the star normal form selects the leftmost child as the branch fixed last, whose role will be determined by the invariant by Corollary~\ref{cor:last_branch_pinned}. We call the leftmost child the \pinned node, and the other children \free nodes. All children of \leafynodes are \free nodes. We now define the normal form, as illustrated in Fig.~\ref{Fig:normal_form_example}l).

\begin{definition}[Normal form]\label{def:normal-form}
Fix an SST with its normal rooting, and an invariant vector $\nu\in\mathbb{F}_2^\beta$, i.e.\ a value $\nu_b$ for every \junction $b$. The normal form $s_\nu$ assigns a \config to every node, parents before children:
\begin{enumerate}
    \item The root is assigned the star normal form.
    \item Let $\tnode$ be a node whose \config has been assigned, but not that of its children. Assign every \free child of $\tnode$ the star normal form. If $\tnode$ is \ajunction, its \pinned child $c$ is assigned last. The \configs of $\tnode$ and of all its other neighbors are then already assigned, and by Corollary~\ref{cor:last_branch_pinned} exactly one compatible role of $c$ toward $\tnode$ realizes $\nu_\tnode$. Assign the \pinned child $c$ the role normal form of that role.
\end{enumerate}
\end{definition}

\begin{proposition}[Normal form properties]
\label{prop:nf-properties}
The normal form is well-defined and unique given the SST and the vector $\nu \in \mathbb{F}_2^\beta$. It is a compatible \config, and therefore determines a normal QASST=(SST,$s_\nu$). It realizes the correct invariants, i.e. the invariant vector of $s_\nu$ is $\nu$. The invariant also parametrizes the normal form, i.e. the map $\nu\mapsto s_\nu$ is a bijection from $\mathbb{F}_2^{\beta}$ onto the set $\mathcal{N}$ of normal forms of the given SST; in particular $|\mathcal{N}|=2^{\beta}$. Moreover, the $2^{\beta}$ normal forms are pairwise not \locallyequivalent, and for a given SST with $\beta$ \junctions, there are at least $2^\beta$ \localcomporbits.
\end{proposition}

\begin{proof}[Proof idea]
The full proof is presented in Appendix~\ref{app:normal-form}. The normal form is built from the root down, and every node is assigned exactly once. No node in its normal form \config is a star facing \afree child, and the \free children have role $\rss$ toward it, so these edges are compatible. The edge to a \pinned child is compatible by the choice of its role. The \pinned child of each \junction $b$ is assigned last among its neighbors, with the role that gives $\nu_b$, so the invariant vector of $s_\nu$ is $\nu$. Different $\nu$ therefore give different normal forms, which are not \locallyequivalent by Corollary~\ref{cor:nu-lc-invariant}.
\end{proof}

In the easiest case where all \junctions are well separated by \leafynodes, the normal form is simple: All nodes which are not \pinned are in star normal form. Only the \configs of \pinned nodes, i.e. the leftmost children of the \junctions, depend on the invariant of their \junction. This binary choice is reflected in the choice of the role $\stC$ or $\rsc$ toward the \junction, and their \config is the corresponding role normal form. Fig.~\ref{Fig:new_invariant_example}b) and e) are examples of this normal form for the easiest case. Their rooting, children order, and \config are in normal form. For clusters of \junctions, the \pinned node can itself be a \junction, which leads to complications.

\subsection{The normal form algorithm}
Having defined the normal form in terms of the invariant vector $\nu$, we next show that it can be reached from every \config on the same SST with the same $\nu$. Section~\ref{sec:controlling-waves} provides two tools to control the \localcomp waves, delivery and cancellation, which are subsequently used in Section~\ref{sec:algorithm} to build the algorithm.

\subsubsection{Controlling waves: delivery and cancellation}
\label{sec:controlling-waves}

Bouchet's algorithm in Section~\ref{sec:known-cases} had to solve two problems: reaching split vertices with \localcomp waves, and not disturbing nodes that are already fixed. In the presence of \junctions the star normal form provides a partial fix to the second one, but reaching the normal form will require \localcomp waves that disturb already fixed nodes. We now generalize both solutions to arbitrary QASSTs. For the first, a known property of split decompositions suffices, which we make explicit. For the second, we prove a general cancellation result for waves.

\paragraph{Wave delivery}
While the graph vertex whose \localcomp delivers a wave into a node via a given split vertex cannot always be found in the neighboring node, it always exists, which is a known property of split decompositions~\cite{GioanPaul2012}. We restate this property in our language, together with a procedure that finds such a graph vertex by inspecting at most $2\beta+2$ nodes. Recall that a graph vertex $u$ is said to be represented by a vertex $v$ if this vertex either is $u$, or if it is a split vertex connected to $u$ on an alternating path that ends at the split vertex with a tree edge.

\begin{lemma}[Delivery]
\label{lem:delivery}
For every node $\tnode$ and every vertex $v\in V_{\tnode}$, there exists a graph vertex $u$ that is represented by $v$. If $v$ is a split vertex, \localcomp at $u$ therefore produces a wave that enters $\tnode$ exactly at $v$.

This vertex $u$ can be found as follows. If $v$ is a graph vertex, return $u=v$. Otherwise, cross the associated tree edge of $v$ to the split vertex $v'$ in the neighboring node $\tnodeb$; if the neighborhood $N_{Q_\tnodeb}(v')$ contains at least one graph vertex, return the lowest index one, and otherwise choose any split vertex of $N_{Q_\tnodeb}(v')$ and repeat.
The procedure returns the desired graph vertex $u$ after at most $2 \beta +2$ iterations, each of which inspects one node in constant time.

\end{lemma}
\begin{proof}
If $v$ is itself a graph vertex, take $u=v$. Otherwise, apply the following procedure. In every node, the split vertex through which it enters has at least one neighbor, since quotient graphs are connected. If none of these neighbors is a graph vertex, one of them is a split vertex, which differs from the entry vertex because no vertex is its own neighbor, and the procedure continues through this vertex into the next node. It therefore moves away from $\tnode$ and never visits a node twice on the tree. By construction, the path alternates between internal and tree edges, and ends with the tree edge of $v$. When a graph vertex $u$ is found, $v$ represents it. Since the wave of $u$ performs \localcomp exactly at the representatives of $u$, and every node has at most one (Section~\ref{sec:lc-qasst}), it enters $\tnode$ exactly at $v$.

The procedure succeeds after at most $2\beta+2$ iterations for the following reason. If the procedure enters \aleafynode at a vertex with role $\rsc$ or $\stC$, which is adjacent to all other vertices, it returns the node's lowest index graph vertex. If it enters at a spoke and the center is a graph vertex, it returns that center. The procedure continues only after entering \ajunction, or \aleafynode at a spoke whose center is a split vertex. In the latter case, it leaves through the center, which has role $\rsc$, so by compatibility it enters the next node at a clique vertex or a star center. That node is \ajunction, or the procedure stops there. No two failing \leafynodes are hence consecutive, and with $\beta$ \junctions the procedure stops and returns a graph vertex after inspecting at most $2\beta+2$ nodes. Each inspection takes constant time if every \config is stored as its type and center rather than as an explicit graph, and every node stores its graph vertices in order and its split vertices in a list. Only the first entry of the graph vertices and at most the first two of the split vertices are needed.
\end{proof}

Identifying such a vertex allows for achieving \localcomp within any node's quotient graph on any vertex, including split vertices. The \localcomp moves we need are always available. We can conveniently use the notation \textit{\localcomp via vertex $v$} to mean that we either perform \localcomp at $v$ if it is a graph vertex or on a graph vertex chosen using Lemma~\ref{lem:delivery} to send in a wave through $v$. If $v$ is a split vertex, the choice of graph vertex does not affect $\tnode$ or any node outside the branch behind $v$. Every such wave enters $\tnode$ at $v$, and from there on its path and its action are determined node by node by the vertex at which it enters and the \config it finds (Section~\ref{sec:lc-qasst}).

\begin{corollary}[Every \config of a single node is reachable]
    For any node $\tnode$ of a QASST, every \config (clique, star with any center) is reachable by a sequence of \localcomps. The \configs of other nodes may change.
\end{corollary}
\begin{proof}
    \Localcomp via the center turns a star into a clique, and \localcomp via a vertex turns a clique into the star centered there. Lemma~\ref{lem:delivery} provides both operations.
\end{proof}

\paragraph{Wave cancellation}
A trivial instance of wave cancellation happens when two \localcomps are applied consecutively to the same graph vertex, since $G*u*u=G$. From the wave picture on the QASST, this is not obvious, since the second wave travels on a \config that was modified by the first wave. Still, the two waves must take the same path and undo each other in every node.
This cancellation happens because the path of a wave through a node depends only on the vertex $v$ at which it enters and on the neighbors of $v$, which the wave does not change ($N_{Q_t*v}(v)=N_{Q_t}(v)$). A second wave entering at the same $v$ also leaves the node through the same split vertices. The two waves also cancel in this node since $Q_t*v*v=Q_t$. Starting at $u$, the second wave retraces the first wave node by node and cancels it everywhere.

Note that the same argument applies as soon as two consecutive waves enter a part of the tree through the same tree edge, even if they start at different graph vertices. They enter the node behind that edge at the same split vertex and from there on travel the same path and cancel. The waves have canceled on the entire branch beyond the edge.
The same reasoning still applies when other \localcomps change parts of the QASST \config between the two waves, but breaks down at a node that was changed in between. %
This leads to the general result.

\begin{theorem}[Wave cancellation]
\label{thm:wave-cancellation-main}
Let two \localcomp waves cross the same tree edge into the branch $B$ behind it, entering at the same split vertex of the node $\tnode$ of $B$ at this edge.
Alternatively, let them start at the same graph vertex $u$, in which case $B$ consists of all nodes and $\tnode$ is the node of $u$.

For a node $\tnodeb$, let $s_0(\tnodeb)$ and $s_1(\tnodeb)$ be its \config right before and right after the first wave, and $s_2(\tnodeb)$ and $s_3(\tnodeb)$ right before and right after the second wave. The \configs might change in between the two waves, e.g. by other \localcomps. Call a node $\tnodeb$ of $B$ \emph{disturbed} if $s_2(\tnodeb)\neq s_1(\tnodeb)$. Then the second wave undoes the first, so $s_3(\tnodeb)=s_0(\tnodeb)$ on every node $\tnodeb$ of $B$ such that no node on the path in the SST from $\tnode$ to $\tnodeb$, including $\tnode$ and $\tnodeb$, is disturbed.
This includes the nodes that neither wave enters. In particular, if no node of $B$ is disturbed, the second wave undoes the first everywhere in $B$.
\end{theorem}
Informally, a second wave that enters through the same tree edge, or starts at the same graph vertex, from there on follows the path of the first wave and undoes it, up to the first node that was changed in between.

\begin{proof}[Proof idea]
The detailed proof is presented in Appendix~\ref{app:normal-form}. Let both waves enter an undisturbed node $\tnodeb$ at the same vertex $v$. The first wave turns $Q_\tnodeb$ into $Q_\tnodeb\ast v$, and since $\tnodeb$ is not disturbed, the second wave finds $Q_\tnodeb\ast v$. As $N_{Q_\tnodeb\ast v}(v)=N_{Q_\tnodeb}(v)$, it leaves $\tnodeb$ through the same split vertices as the first, and since $(Q_\tnodeb\ast v)\ast v=Q_\tnodeb$, it follows that $s_3(\tnodeb)=s_0(\tnodeb)$. The neighbors of $\tnodeb$ farther from $\tnode$ are again entered by both waves at the same vertex, or by neither. So if they are not disturbed, the same argument applies there. It breaks down at a disturbed node and behind it. Since both waves enter $\tnode$ at the same vertex, induction on the distance from $\tnode$ gives $s_3=s_0$ on every node in $B$ whose path to $\tnode$ contains no disturbed node.
\end{proof}

One concrete application of the theorem is in showing that the center of a star can be freely switched between all graph vertices without disturbing any other node. We have already seen an example in Fig.~\ref{Fig:new_invariant_example}f)--h). Let \aleafynode $\tnode$ be a star centered at a graph vertex $x$, and suppose we want it centered at another graph vertex $y$. \Localcomp at $x$ turns $\tnode$ into a clique, and \localcomp at $y$ then turns it into the star centered at $y$. In both steps the graph vertex at which we act is adjacent to every split vertex of $\tnode$, so both waves leave $\tnode$ through all of its tree edges. Nothing changes in between, so by Theorem~\ref{thm:wave-cancellation-main} applied to all those edges, the second wave undoes the first everywhere outside $\tnode$.

The normal form algorithm heavily relies on this theorem.

\subsubsection{The algorithm}
\label{sec:algorithm}

\begin{algorithm}[h!]
\caption{Normal form of a QASST}\label{alg:normal-form}
\begin{algorithmic}[1]
\Require the QASST $(\SST, s)$ of a connected DH graph $G$ on $n \geq 3$ vertices
\Ensure the normal form $(\SST, s_\nu)$, and the graph vertices $u_1,\dots,u_k$ at which \localcomp was performed
\Statex
\Procedure{FromBelow}{$\tnode$}
\Statex \hspace{\algorithmicindent}\textit{Requires:} $\tnode$ is the root, or its role toward its parent is not $\rsc$ (Lemma~\ref{lem:from-below})
    \If{$\tnode$ is not in star normal form}
        \If{$\tnode$ is a star}
            \State \localcomp via its center %
        \EndIf
        \State \localcomp via $\anchorof{\tnode}$ %
    \EndIf
\EndProcedure
\Statex
\Procedure{FixChildren}{$\tnode$} %
    \If{$\tnode$ is in star normal form}
        \ForAll{\free children $c$ of $\tnode$}
            \State \Call{FromBelow}{$c$}
        \EndFor
    \ElsIf{$\tnode$ is a clique}
        \State \localcomp via $\anchorof{\tnode}$ %
        \ForAll{\free children $c$ of $\tnode$}
            \State \Call{FromBelow}{$c$}
        \EndFor
        \State \localcomp via $\anchorof{\tnode}$ %
    \Else{ ($p$ split vertex facing parent of $\tnode$)} %
        \State \localcomp via $p$, at a graph vertex $u$ %
        \State \localcomp via $\anchorof{\tnode}$ %
        \ForAll{\free children $c$ of $\tnode$}
            \State \Call{FromBelow}{$c$}
        \EndFor
        \State \localcomp via $\anchorof{\tnode}$ %
        \State \localcomp at the same $u$ %
    \EndIf
    \If{$\tnode$ is \ajunction and its \pinned child $c$ has role $\rss$ toward $\tnode$}
        \State \Call{FromBelow}{$c$}
    \EndIf
\EndProcedure
\Statex
\Procedure{NormalForm}{}
    \State root the SST in its normal rooting
    \State \Call{FromBelow}{root} %
    \ForAll{nodes $\tnode$ with children, parents before children}
        \State \Call{FixChildren}{$\tnode$} %
    \EndFor
\EndProcedure
\end{algorithmic}
\end{algorithm}

\begin{figure*}[th!]
  \centering
  \scriptsize                      %
  \def\svgwidth{\textwidth}
  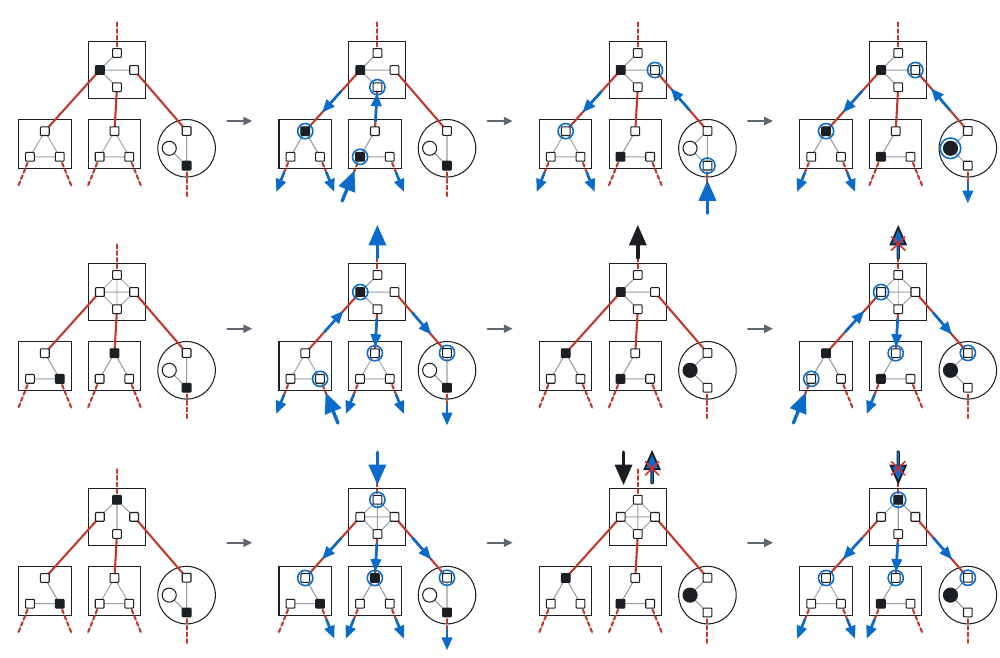
    \caption{Illustration of how the algorithm brings the children of a fixed node to normal form. Each row is one case of \textproc{FixChildren}$(\tnode)$ in Lemma~\ref{lem:unit-cell} for the \junction $\tnode$ with the \pinned child left and two \free children. Dashed tree edges lead to the rest of the QASST. Thick arrows represent waves sent in from graph vertices outside the panel by Lemma~\ref{lem:delivery}. A black arrow on the parent edge is a wave not yet undone. Once another wave cancels it outside the subtree of $\tnode$ by Theorem~\ref{thm:wave-cancellation-main}, they are crossed out in red.
    (a)--(d)~$\tnode$ in star normal form. \textproc{FromBelow} brings the middle child from a clique to star normal form in~(b), and moves the center of the right child to its graph vertex in~(c),~(d). All waves enter $\tnode$ at a spoke and are funneled into the \pinned child, not reaching the parent and the other \free child.
    (e)--(h)~$\tnode$ a clique. In~(f), \localcomp via $\anchorof{\tnode}$ brings $\tnode$ to star normal form. Applying the case of the first row fixes the \free children~(g), and \localcomp via $\anchorof{\tnode}$ restores the clique and cancels the wave to the parent~(h).
    (i)--(l)~$\tnode$ the star facing its parent. \Localcomp via the split vertex of $\tnode$ facing the parent (at a graph vertex $u$) turns $\tnode$ into a clique~(j). The operations in row~2 fix the \free children~(k), and \localcomp at the same $u$ restores $\tnode$ and everything outside its subtree~(l).
    The last waves in (h) and (l) reach the \free children at a spoke, so they stay fixed. The \pinned child ends with the role determined by $\nu_\tnode$ (Corollary~\ref{cor:last_branch_pinned}). Here they are already in role normal form.}
  \label{Fig:unit_cell_rows}
\end{figure*}

We now use the results of Section~\ref{sec:controlling-waves} to build the algorithm. The algorithm can be described in a local ``unit cell'', updating one node and its children at a time, while ignoring the \config of the rest of the tree. Delivery (Lemma~\ref{lem:delivery}) provides every \localcomp needed within this unit cell, if necessary, via a wave sent in from outside. Wave cancellation (Theorem~\ref{thm:wave-cancellation-main}) protects the other nodes if we can arrange the corresponding \localcomp waves in canceling pairs.

Algorithm~\ref{alg:normal-form} follows the iteration in Definition~\ref{def:normal-form} of the normal form, implementing the normal form from the root down step by step.
We say that it \emph{fixes} a node when it brings it to the \config that is assigned to it in the normal form $s_\nu$.
The algorithm first fixes the root, and then repeats a single operation, \textproc{FixChildren}$(\tnode)$, which fixes the children of $t$ and therefore implements step~2 of Definition~\ref{def:normal-form}. This operation is applied to every node $\tnode$ with children, parents before children, for example in breadth-first order.

\begin{figure*}[!p]
  \centering
  \scriptsize                      %
  \def\svgwidth{\textwidth}
  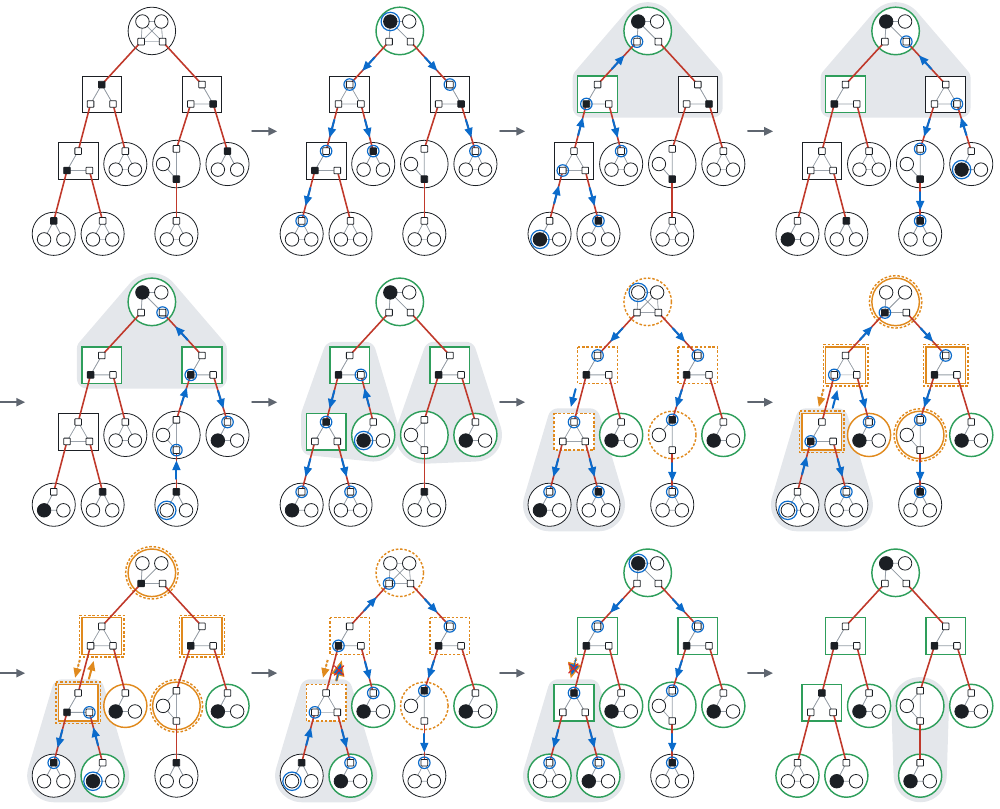
  \caption{Algorithm~\ref{alg:normal-form} applied to a QASST with three \junctions, with symbols as in Fig.~\ref{Fig:unit_cell_rows}. For each application of \textproc{FixChildren}, the fixed node and its children to be brought to normal form are marked in gray. The outline colors mark the state of each node: black, not yet fixed; green, fixed; orange, fixed but passed by a wave that still has to be canceled (dashed for the wave from outside, solid for the wave sent up, with two rings for nodes passed by both). On the parent edge leading out of the current gray region, the waves that still need to be canceled are represented by orange arrows in the same styles. (a)~Start, with the invariants $\nu_1,\nu_2,\nu_3$. (b)~The root is fixed. (c)--(e)~\textproc{FixChildren} at the root. (f)~\textproc{FixChildren} at \junction~1. For \junction~2 no \localcomps are required. (g)--(k)~\textproc{FixChildren} at \junction~3, the star facing its parent (the case in the last row of Fig.~\ref{Fig:unit_cell_rows}). It is temporarily brought first to a clique and then to star normal form in~(g)--(h), its \free child is fixed in (i), and (j)--(k) reverse the temporary change. (l)~\textproc{FixChildren} at the node containing $9$. The \localcomps ${\ast}9\,{\ast}10\,{\ast}9$ temporarily bring the node to star normal form, fix its \free child, and bring the node back to the clique (the case in the second row of Fig.~\ref{Fig:unit_cell_rows}). The result is the final normal form. The invariants at the three \junctions are unchanged.}
  \label{Fig:normal_form_example}
\end{figure*}

We first guarantee that Algorithm~\ref{alg:normal-form} transforms an initial QASST to normal form in Theorem~\ref{thm:normal-form}. In the rest of the section, we then explain how the algorithm works. We first show how \textproc{FromBelow} fixes a single node using only \localcomps from its own subtree. We then go through \textproc{FixChildren}, which contains a case distinction by the \config of $\tnode$ (Lemma~\ref{lem:unit-cell}, see Fig.~\ref{Fig:unit_cell_rows}). We then prove the theorem and end the section with a complete run on an example QASST (Fig.~\ref{Fig:normal_form_example}).

\begin{theorem}[Normal form algorithm]\label{thm:normal-form}
    Let $G$ be a connected DH graph on $n \geq 3$ vertices with $\QASST(G) = (\SST, s)$ and invariant vector $\nu$. Given $\QASST(G)$, Algorithm~\ref{alg:normal-form} runs in $O(n^2)$ time and performs \localcomps at graph vertices $u_1,\dots,u_k$, in this order, with $k = O(n)$, such that
    \begin{equation*}
        \QASST(G * u_1 * \cdots * u_k) = (\SST, s_\nu),
    \end{equation*}
    where $s_\nu$ is the normal form of Definition~\ref{def:normal-form}.
\end{theorem}

\begin{lemma}[FromBelow]
\label{lem:from-below}
Consider the QASST in its normal rooting, and let $\tnode$ be a node that does not face its parent $\tnodeb$, or let $\tnode$ be the root. Then \textproc{FromBelow}$(\tnode)$ brings $\tnode$ to star normal form by at most two \localcomps at graph vertices in the subtree of $\tnode$. Moreover, if $\tnode$ is not the root:
\begin{enumerate}
    \item if $\tnodeb$ is a star not facing $\tnode$, every wave of \textproc{FromBelow}$(\tnode)$ that reaches $\tnodeb$ enters it at a spoke, leaves it unchanged and continues only through its center.
    \item if $\tnode$ was a star, every node outside the subtree of $\tnode$ ends unchanged.
\end{enumerate}
\end{lemma}
\begin{proof}
If $\tnode$ is in star normal form, nothing is done. Otherwise, if $\tnode$ is a star, \localcomp via its center makes it a clique, and \localcomp via $\anchorof{\tnode}$ then gives the star normal form. If $\tnode$ is a clique, only the second local complementation is performed. Neither the center of $\tnode$ nor $\anchorof{\tnode}$ is the split vertex toward $\tnodeb$, since $\tnode$ does not face $\tnodeb$ and the star normal form does not either. So each \localcomp is via a vertex $w$ other than the split vertex toward $\tnodeb$, and therefore at a graph vertex inside the subtree of $\tnode$ by Lemma~\ref{lem:delivery}. A wave starting there can leave the subtree only across the edge to $\tnodeb$, and it enters $\tnodeb$ at the split vertex toward $\tnode$.

In case~1, this split vertex has role $\rss$. \Localcomp at a spoke leaves a star unchanged, and the wave continues only through the center. In case~2, if $\tnode$ was not yet in star normal form, both \localcomps act at a vertex adjacent to all other vertices of $Q_\tnode$, the center of the star and then $\anchorof{\tnode}$ in the clique, so both waves cross into $\tnodeb$. They are consecutive, so the second undoes the first outside the subtree by Theorem~\ref{thm:wave-cancellation-main}. For the root, the same two \localcomps give star normal form, and its subtree is the whole QASST.
\end{proof}

Starting with a fixed node $t$, its \free children are easy to fix when $\tnode$ is in star normal form. \textproc{FixChildren}$(\tnode)$ therefore follows a single idea: put $\tnode$ into star normal form temporarily, fix the \free children, and undo the temporary change on $\tnode$.

\begin{lemma}[FixChildren]
\label{lem:unit-cell}
Let the QASST have a configuration with invariant vector $\nu$, and let $\tnode$ be a node with children such that $\tnode$ and its parent, if any, have the \config that the normal form $s_\nu$ assigns to them. Then \textproc{FixChildren}$(\tnode)$ gives every child of $\tnode$ the \config that $s_\nu$ assigns to it, and leaves $\tnode$ and every node outside its subtree unchanged. Nodes below the children of $\tnode$ may change.
\end{lemma}
\begin{proof}
    Since $\tnode$ has the \config that the normal form $s_\nu$ assigns to it, it is in star normal form, a clique, or the star facing its parent, so the three cases below are exhaustive.  The last two do not occur if $\tnode$ is the root, which $s_\nu$ assigns the star normal form. We next consider these cases separately.

    \emph{The node $\tnode$ is in star normal form (lines 10--13).} When $\tnode$ is in star normal form, its center is a graph vertex or faces the \pinned child. So every \free child $c$ sits at a spoke of $\tnode$ and, by compatibility, does not face it. \textproc{FromBelow}$(c)$ then fixes $c$, and by Lemma~\ref{lem:from-below} its waves leave $\tnode$ unchanged and continue only through its center: they end at a graph vertex if $\tnode$ is \aleafynode, or are funneled into the \pinned child if $\tnode$ is \ajunction. Nothing reaches the parent of $\tnode$ or its other \free children. The argument uses only that $\tnode$ is in star normal form, not that this is the \config $s_\nu$ assigns to $\tnode$, nor anything about its parent. It therefore also applies in the next two cases, where $\tnode$ is in star normal form only temporarily. The operation is visualized in the first row of Fig.~\ref{Fig:unit_cell_rows}.

    \emph{The node $\tnode$ is a clique (lines 14--19).} When $\tnode$ is a clique, fixing the free children would send up waves
    that get sent on to the parent of $\tnode$ instead of blocking them or funneling them back down
    to the \pinned child. We instead first transform it to star normal form by \localcomp via its \anchor $\anchorof{\tnode}$. This sends a wave into all free children (which are unfixed) and the parent of $\tnode$. We can then apply the previous case to fix all free children of $\tnode$. In this process, no waves are sent up to $\tnode$'s parent, and the \config of $\tnode$ is unchanged. \Localcomp via $\anchorof{\tnode}$ again then turns $\tnode$ back into the clique. If $\tnode$ is \ajunction, this wave may start at a different graph vertex than the first, since the subtree of the \pinned child may have changed in between, but it still enters $\tnode$ at $\anchorof{\tnode}$. It is therefore again sent into all \free children and the parent of $\tnode$. Since no node outside the subtree of $\tnode$ changed between the two waves to the parent, they cancel on those nodes by Theorem~\ref{thm:wave-cancellation-main}. The star normal form on the \free children is not destroyed since the wave enters them through a spoke. The wave either ends or is sent into their \pinned child. $\tnode$ and its \free children have their normal form \configs.
    The operation is visualized in the second row of Fig.~\ref{Fig:unit_cell_rows}.

    \emph{The node $\tnode$ is the star centered toward the parent (lines 20--28).} The last case is when $\tnode$ is the star centered at the
    split vertex facing its parent. It can only change through a wave from above, so here, and only here,
    we need a \localcomp outside the subtree of $\tnode$: \localcomp via the split vertex $p$ facing the parent, delivered from a graph vertex $u$ that we record, turns $\tnode$ into a clique. From there, applying the clique case fixes the \free children and keeps $\tnode$ a clique. Even though waves were sent up to the parent in the meantime, they canceled, and so $\tnode$ and every node outside its subtree are unchanged since the \localcomp at $u$. Another \localcomp at the same graph vertex $u$ therefore reverses the first one on $\tnode$ and every node outside its subtree by Theorem~\ref{thm:wave-cancellation-main} because the path from $u$ to any of them avoids the nodes below $\tnode$. The node $\tnode$ is turned
    back to the star facing its parent, and the wave travels on to all its children. As for the clique case, it does
    not destroy the star normal form on its \free children since it arrives at a spoke. The node $\tnode$ and its \free
    children have their normal form \configs.
    The operation is visualized in the third row of Fig.~\ref{Fig:unit_cell_rows}.

    \emph{The \pinned child (lines 29--31).} If the node $\tnode$ is \ajunction, the \pinned child $c$ remains, and this is the only point where the invariant enters the algorithm. By assumption, $\tnode$ and its parent had their normal form \configs before the operation, and by the cases above both are back in their normal form now.
    The \free children have just been brought to star normal form, which is their normal form \config. Hence $\tnode$ and all its neighbors except $c$ have the \configs that $s_\nu$ assigns to them.
    The current \config has invariant $\nu_\tnode$ at $\tnode$ (Theorem~\ref{thm:nu-invariant}) and agrees with $s_\nu$ on $\tnode$ and its other neighbors, so by Corollary~\ref{cor:last_branch_pinned} the role of $c$ toward $\tnode$ is already the one that Definition~\ref{def:normal-form} assigns to $c$. Hence $c$ has its normal form \config once it is in the role normal form of this role.
    For the roles $\stC$ and $\rsc$, nothing has to be done.
    For the role $\rss$, $c$ does not face $\tnode$, and \textproc{FromBelow}$(c)$ brings $c$ to star normal form, the role normal form of $\rss$. Since $c$ is a star, every node outside its subtree ends unchanged (Lemma~\ref{lem:from-below}, case~2).

    Overall, the \configs of $t$ and all nodes outside its subtree are unchanged. All of $\tnode$'s children are in the \config $s_\nu$ assigns to them.
\end{proof}

\begin{proof}[Proof of Theorem~\ref{thm:normal-form}]
    Since $G$ is DH and connected on $n \geq 3$ vertices, its QASST=(SST,$s$) has a connected SST and $s$ is a compatible \config of only cliques and stars. Its invariant vector is $\nu$ and does not change by Theorem~\ref{thm:nu-invariant} because Algorithm~\ref{alg:normal-form} only applies \localcomps.

    \emph{Correctness.} Let $\tnode_1, \tnode_2, \dots$ be the nodes with children, in the order in which the loop treats them. We show by induction that after the $i$-th operation, the root and all children of $\tnode_1, \dots, \tnode_i$ have their \configs in $s_\nu$. For $i = 0$, this holds for the root after line~35. Now consider the operation on $\tnode = \tnode_{i+1}$. Since every node comes after its parent, $\tnode$ is the root or a child of some $\tnode_j$ with $j \le i$, and so is its parent. By the induction hypothesis, both have their \configs in $s_\nu$, as required by Lemma~\ref{lem:unit-cell}. This guarantees that \textproc{FixChildren}$(t)$ gives the children of $\tnode$ their \configs in $s_\nu$, and changes no other node except nodes below these children.
    None of the nodes covered by the hypothesis lies there: such a node would be the child of a descendant of $\tnode$ (a node in the subtree of $\tnode$ other than $\tnode$ itself), and every descendant of $\tnode$ comes after $\tnode$, since every node comes after its parent.
    So the claim holds after the operation on $\tnode_{i+1}$. After the last operation, every node is the root or a child of some $\tnode_j$, so the \config is $s_\nu$. Recording the graph vertices $u_1,\dots,u_k$ at which \localcomps are performed in order, it follows that QASST($G*u_1*\dots*u_k$) $=$ (SST,$s_\nu$) since the SST is invariant.

    \emph{Length.} \textproc{FromBelow} is applied to every node at most once: the root in line~35, every other node as a \free or \pinned child of its parent. Each application uses at most two \localcomps by Lemma~\ref{lem:from-below}. \textproc{FixChildren} is also applied to each node at most once and adds at most four additional \localcomps:  two if the node is a clique and four if it is the star facing its parent.
    The SST of a graph on $n$ vertices has at most $n-2$ internal nodes, since every node has degree at least three in the tree whose leaves are the $n$ graph vertices, so $k = O(n)$.

    \emph{Running time.} If the graph vertices of each node are not stored in increasing order, we first sort them in $O(n)$ time: a pass over all nodes records for every graph vertex the node that holds it, and a pass over the graph vertices $1,\dots,n$ in turn appends each to the list of its node. The normal rooting takes $O(n)$ time. The root is the node with the lowest index graph vertex, and a breadth-first search from it gives every node its parent and an order with parents before children. A first pass, children before parents, gives every node a key, the lowest index graph vertex in its subtree (the minimum of the first of its own graph vertices, if it has any, and the keys of its children). It remains to sort every child list by key. Instead of sorting each list separately, we sort all of them at once with a bucket sort. Since keys are graph vertex indices, we use one bucket for each index $1,\dots,n$ and put every node except the root into the bucket of its key. We then go through the buckets in increasing order and append each node to the child list of its parent. Since nodes are appended in increasing order of their keys, every child list comes out sorted. A bucket can hold several nodes, but never two siblings: their subtrees are disjoint, so their keys differ. Therefore the order within a bucket does not matter. This concludes the normal rooting. All these steps take $O(n)$ time, and so does the overall normal rooting.
    Finally, it remains to bound the cost of the \localcomps. Finding the graph vertex for a \localcomp via a split vertex inspects at most $2\beta+2$ nodes in constant time each, so it takes $O(\beta)$ time (Lemma~\ref{lem:delivery}). Performing the \localcomp updates the \configs of the nodes its wave visits. Each single update is constant time when the \config is stored as its type and center and not as a literal graph (as in Lemma~\ref{lem:delivery}). The wave visits $O(n)$ nodes, so each \localcomp takes $O(n)$ time. Since $\beta < n$, finding the graph vertex and performing the \localcomp takes $O(n)$ time.
    With $O(n)$ \localcomps, the total is $O(n^2)$.
\end{proof}

Figure~\ref{Fig:normal_form_example} shows the algorithm on a larger QASST. It contains adjacent \junctions and the more difficult case where a \junction is the star facing its parent when \textproc{FixChildren} is applied to it. During each application of \textproc{FixChildren}, the node and its children are highlighted. The example shows how \localcomp via a split vertex is realized by sending a wave from a graph vertex outside the region. In particular, it illustrates how cancelling waves take the same path and reverse each other.

\section{Classification and counting of local complementation orbits}\label{sec:classification}

\subsection{Classification of orbits}
We combine the results of Sections~\ref{sec:invariant} and~\ref{sec:normal-form} into a complete classification of the \localcomporbits of labeled DH graphs. Labeled means that vertices are never exchanged: two graphs are locally equivalent only if a sequence of \localcomps turns one into the other. As in the rest of the paper, we state the classification for connected graphs. Remark~\ref{rem:disconnected} extends this classification to disconnected graphs.

\begin{theorem}[Classification]\label{thm:main}
    Let $G$ and $G'$ be connected DH graphs on the same $n \geq 3$ vertices, with $m$ and $m'$ edges, respectively.
    \begin{enumerate}[label=(\roman*)]
        \item $G$ and $G'$ are \locallyequivalent if and only if they have the same SST and invariant vector (labeled by the \junctions).
        \item An SST with $\beta$ \junctions carries exactly $2^\beta$ \localcomporbits, one for each $\nu\in\mathbb{F}_2^\beta$. The normal form $(\SST, s_\nu)$ is a canonical representative of the orbit with invariant vector $\nu$.
        \item Whether $G$ and $G'$ are locally equivalent can be decided in $O(n+m+m')$ time, $O(n)$ time once both QASSTs are known.
        \item If they are, a sequence of $O(n)$ \localcomps that transforms $G$ into $G'$ can be computed in $O(n^2)$ time.
    \end{enumerate}
\end{theorem}

\begin{proof}
    (i) Suppose $G$ and $G'$ have the same SST and the same invariant vector $\nu$. By Theorem~\ref{thm:normal-form}, there are graph vertices such that $\QASST(G\ast u_1\ast\cdots\ast u_k) = \QASST(G'\ast u'_1\ast\cdots\ast u'_{k'}) = (\SST, s_\nu)$. A QASST determines its graph, so the two graphs are equal. Since every \localcomp is its own inverse,
    \begin{equation*}
        G' = G \ast u_1 \ast\cdots\ast u_k \ast u'_{k'} \ast\cdots\ast u'_1 .
    \end{equation*}
    Conversely, \localcomp leaves the SST (Section~\ref{sec:lc-qasst}) and $\nu$ (Corollary~\ref{cor:nu-lc-invariant}) invariant.

    (ii)  By Proposition~\ref{prop:nf-properties}, each $s_\nu$ is a compatible \config on the SST with invariant vector $\nu$. By (i), the $2^\beta$ normal forms lie in distinct orbits, and every graph with this SST lies in the orbit of exactly one of them.

    (iii) The QASSTs of $G$ and $G'$, and with them their SSTs and \configs, can be computed in $O(n+m)$ and $O(n+m')$ time~\cite{Dahlhaus2000,Charbit2012}. Comparing the two SSTs takes $O(n)$ time: we compute both normal rootings in $O(n)$ time (proof of Theorem~\ref{thm:normal-form}) and traverse the two ordered trees simultaneously, comparing at each pair of nodes the graph vertices and the number of children. Since the normal rooting depends only on the SST, the two SSTs are equal if and only if no difference is found. The traversal also matches the \junctions of the two SSTs, so the invariant vectors can be compared \junction by \junction. Each bit $\nubit{\tnode}{b}$ depends only on the roles at a single tree edge (Definition~\ref{def:nu}), and there are at most $n-3$ tree edges. Computing all invariants hence takes $O(n)$ time.

    (iv) The sequence in (i) has $k + k' = O(n)$ entries, and both halves are computed in $O(n^2)$ time by Theorem~\ref{thm:normal-form}.
\end{proof}

\begin{remark}[Disconnected graphs]\label{rem:disconnected}
    \Localcomp acts on each component of a graph separately and never changes the components. Theorem~\ref{thm:main} therefore extends to disconnected DH graphs component by component. Two DH graphs are locally equivalent if and only if they have the same components, and on each component the same SST and the same invariant vector. If the SSTs of the components have $\beta$ \junctions in total, their total number of \localcomporbits is $2^\beta$, and the orbit of a graph is the product of the orbits of its components. The decision and the transforming sequence are obtained component by component, within the same time bounds. Components with at most two vertices have no SST in our sense, but their orbit is trivial.
\end{remark}

\subsection{Counting orbit sizes}
By Theorem~\ref{thm:main}, the orbit of $G$ consists of the compatible \configs on $\SST(G)$ with the invariant vector $\nu$ of $G$. The number of graphs in each orbit is generally exponentially large in $n$. We next show that their number can be computed efficiently without explicitly enumerating them.

\begin{proposition}[Orbit size]\label{prop:orbit-size}
    Given the QASST of a connected DH graph $G$ on $n$ vertices, the size of its \localcomporbit can be computed with $O(n)$ arithmetic operations on $O(n)$ bit integers. Without the invariant conditions, the same computation gives the number of DH graphs with $\SST(G)$.
\end{proposition}
\begin{proof}
    The proof is in Appendix~\ref{app:classification}. It goes through the algorithm described below and proves that it implements the counting using $O(n)$ arithmetic operations.
\end{proof}

Counting is tractable because it can be reduced to dynamic programming on a tree, which reflects the fact that every condition is local on the tree. %
We sweep once up the SST in its normal rooting. For every node, we locally count the different ways in which its subtree can be arranged and which bit this subtree contributes to the parity at the parent. These numbers are computed from those of its children, which are independent of each other. At the root, this gives the orbit size.

Note that the parity $\sum_{\tnodeb\sim\tnode}\nubit{\tnodeb}{\tnode} \bmod 2$ at $\tnode$ is an invariant only if $t$ is \ajunction, in which case it must equal $\nu_t$ of the initial graph. For bookkeeping, we still keep track of this parity for all nodes, keeping in mind that it is unconstrained for \leafynodes.

\emph{\Configs of a single node.} A node $\tnode$ with children $c_1,\dots,c_{K_\tnode}$ and $L_\tnode$ graph vertices is a clique or a star centered at one of its vertices. Each choice fixes the roles of $\tnode$ toward its parent and its children, as listed in Table~\ref{tab:node-configs}.
\begin{table}[H]
    \centering
    \caption{The \configs of a node $\tnode$ with $K_\tnode$ children and $L_\tnode$ graph vertices, the roles they give toward its parent and its children, and how many \configs of each kind there are.}
    \label{tab:node-configs}
    \small\setlength{\tabcolsep}{4pt}
    \begin{tabular}{lccc}
        \config of $\tnode$ & parent & children & count \\ \hline
        clique & $\stC$ & all $\stC$ & $1$ \\
        star at the parent & $\rsc$ & all $\rss$ & $1$ \\
        star at a graph vertex & $\rss$ & all $\rss$ & $L_\tnode$ \\
        star at child $c_j$ & $\rss$ & $\rsc$ to $c_j$, else $\rss$ & $K_\tnode$
    \end{tabular}
\end{table}

\emph{What a node tells its parent.} Let $\tnode$ be a node other than the root, with parent $p$. The subtree of $\tnode$ is connected to the rest of the QASST only through the edge $\{\tnode,p\}$. Only the role $q$ of $p$ toward $\tnode$ matters for the subtree: it decides which roles of $\tnode$ toward $p$ are compatible, and if $\tnode$ is \ajunction, it fixes the last bit $\nubit{p}{\tnode}$ of its parity. Conversely, the parent needs from the subtree only the bit $\delta=\nubit{\tnode}{p}$ that $\tnode$ contributes to the parity at $p$. So $\tnode$ passes up the numbers $W_\tnode(q,\delta)$ of compatible \configs of its subtree in which the role of $\tnode$ toward $p$ is compatible with $q$, $\tnode$ contributes the bit $\delta$ to $p$, and every \junction of the subtree, $\tnode$ included, satisfies its invariant if $p$ has role $q$ toward $\tnode$. These six numbers, for the three roles $q$ and two bits $\delta$, are all that the parent needs to know about the subtree.

\emph{Combining the children.} At the node $\tnode$, we subsequently compute $W_\tnode$ from the messages $W_{c_i}$ of its children. Fix a \config of $\tnode$, i.e.\ a row of the table, with roles $q_i$ toward its children $c_i$. The \configs on the subtrees of the children can be chosen independently, so their counts multiply, and their bit contributions to $\tnode$ add modulo~$2$. Both can be realized at once by writing the counts as polynomials in a variable $z$ with $z^2=1$, where the power of $z$ encodes the bit. With $W_c(q)=W_c(q,0)+W_c(q,1)\,z$, we use the product $\conv$ defined by
\begin{align}
    &(a_0 + a_1 z) \conv (b_0 + b_1 z) \nonumber\\
    &\qquad\equiv (a_0b_0 + a_1b_1) + (a_0b_1 + a_1b_0)\, z .
\end{align}
This product is commutative and associative, so a product over several children does not depend on their order.
In this way $\bigconv_i W_{c_i}(q_i)$ counts the \configs of the subtree with the given \config at $\tnode$, split by the parity $\varepsilon$ of the sum of the bits $\nubit{c_i}{\tnode}$ over all children.

Next we sum over the possible \configs of a node $\tnode$ and group these. Let $D_\tnode(r,\varepsilon)$ be the number of compatible \configs of the subtree of $\tnode$ in which $\tnode$ has role $r$ toward its parent, every \junction strictly below $\tnode$ satisfies its invariant, and the bits $\nubit{c_i}{\tnode}$ of the children of $\tnode$ add up to $\varepsilon$ modulo~$2$. If $\tnode$ is \ajunction, its invariant is not imposed yet, since its parity also depends on the bit of the parent edge. Summing the products above over the rows of Table~\ref{tab:node-configs}, grouped by $r$, we obtain these numbers as the polynomials $D_\tnode(r)=D_\tnode(r,0)+D_\tnode(r,1)\,z$:
\begin{align*}
    D_\tnode(\stC) &= \bigconv_{i} W_{c_i}(\stC), \\
    D_\tnode(\rsc) &= \bigconv_{i} W_{c_i}(\rss), \\
    D_\tnode(\rss) &= L_\tnode \bigconv_{i} W_{c_i}(\rss) \;+\; \sum_{j} W_{c_j}(\rsc) \conv \bigconv_{i\neq j} W_{c_i}(\rss),
\end{align*}
where an empty product is $1$ and an empty sum is $0$.

\emph{Imposing the role of the parent.} We now compute $W_\tnode$ from $D_\tnode$. The counts $D_\tnode$ are sorted by the role $r$ of $\tnode$ toward its parent, but we want $W_\tnode$, sorted by the role $q$ of the parent toward $\tnode$ and by the bit $\delta$. Fixing $q$ also fixes the last bit of the parity at $\tnode$, so for \ajunction the invariant is checked in the same step. So let $p$ have role $q$ toward $\tnode$, and let $\delta$ be a bit. By Lemma~\ref{lem:two-roles}, exactly one role $r$ of $\tnode$ toward $p$ is compatible with $q$ and gives the bit $\delta=\nubit{\tnode}{p}$. The roles $q$ and $r$ together then also fix the last bit $\sigma=\nubit{p}{\tnode}$. The combinations of roles and bits are:
\begin{center}
\small\setlength{\tabcolsep}{4pt}
\begin{tabular}{c|cc|cc|cc}
    $q$ & \multicolumn{2}{c|}{$\stC$} & \multicolumn{2}{c|}{$\rsc$} & \multicolumn{2}{c}{$\rss$}\\
    $\delta$ & $0$ & $1$ & $0$ & $1$ & $0$ & $1$\\\hline
    $r$ & $\rsc$ & $\rss$ & $\rsc$ & $\stC$ & $\stC$ & $\rss$\\
    $\sigma$ & $1$ & $0$ & $0$ & $0$ & $1$ & $1$
\end{tabular}
\end{center}
The parity of $\tnode$ is $\varepsilon+\sigma$, which has to equal $\nu_\tnode$ if $\tnode$ is \ajunction. If $\tnode$ is \aleafynode, either parity is allowed, leading to
\begin{align*}
    W_\tnode(q,\delta)=
    \begin{cases}
        D_\tnode\bigl(r,\ \nu_\tnode + \sigma\bigr) & \text{if $\tnode$ is \ajunction},\\[4pt]
        D_\tnode(r,0)+D_\tnode(r,1) & \text{otherwise}.
    \end{cases}
\end{align*}
The invariant of \ajunction is thus checked at the \junction itself, once for each role its parent may have.

\emph{The sweep.} At a node without children, the products are empty, so $D_\tnode(\stC)=D_\tnode(\rsc)=1$ and $D_\tnode(\rss)=L_\tnode$. From $D$, we calculate $W$. This fixes the counts at the bottom of the tree. In the sweep upwards, the $W$ of all children are known, and from them we can calculate those for the node one layer up until we reach the children of the root.

\emph{The root.} The root has no parent, so of the \configs in the table only the star at the parent does not exist. The remaining ones, the clique and the stars centered at a graph vertex or at a child, are exactly those counted by $D_\tnode(\stC)$ and $D_\tnode(\rss)$. We therefore compute $D_{\text{root}}(\stC)$ and $D_{\text{root}}(\rss)$ with the same formulas as for any other node. They count the graphs of the orbit in which the root is a clique and a star, respectively. In the normal rooting, the root holds graph vertices, so it has no invariant and both parities count. The orbit size is therefore
\[
    D_{\text{root}}(\stC,0)+D_{\text{root}}(\stC,1)+D_{\text{root}}(\rss,0)+D_{\text{root}}(\rss,1).
\]
This concludes the orbit size counting algorithm. Each node costs $O(K_\tnode+1)$ operations once the products over all children except $c_j$ are implemented using prefix and suffix products. The entire algorithm runs in $O(n)$ arithmetic operations on $O(n)$ bit integers.

\emph{Counting all compatible \configs on an SST.} We might also want to know the total number of DH graphs with a given SST, or equivalently the total number of compatible \configs on this SST, not just those in a single orbit. Summing the orbit sizes does not work for large SSTs since there are $2^\beta$ of them. However, counting all compatible \configs follows as a simple generalization of the algorithm.  It works by never enforcing any invariant value, by always choosing the second case for $W_\tnode$, even for \junctions.

\emph{Example.} The SST of Fig.~\ref{Fig:new_invariant_example} has one \junction $b$, adjacent to three nodes $t_{1,2},t_{3,4},t_{5,6}$ with two graph vertices each. We root it at $t_{1,2}$, so $b$ has the children $t_{3,4}$ and $t_{5,6}$. These have $D(\stC)=D(\rsc)=1$ and $D(\rss)=2$, and since they are \leafynodes, each has $W(\stC)=1+2z$, $W(\rsc)=1+z$ and $W(\rss)=1+2z$. At $b$, with $L_b=0$ and $K_b=2$, this gives $D_b(\stC)=D_b(\rsc)=(1+2z)\conv(1+2z)=5+4z$ and $D_b(\rss)=2\,(1+z)\conv(1+2z)=6+6z$. Imposing the role of $t_{1,2}$ towards $b$ gives results for $W_b$ that depend on the invariant
\[
    \begin{array}{c|ccc}
        & W_b(\stC) & W_b(\rsc) & W_b(\rss) \\ \hline
        \nu_b=0 & 4+6z & 5+5z & 4+6z \\
        \nu_b=1 & 5+6z & 4+4z & 5+6z
    \end{array}
\]

At the root $t_{1,2}$, with $L_{t_{1,2}}=2$ and $K_{t_{1,2}}=1$, we get $D_{t_{1,2}}(\stC)=W_b(\stC)$ and $D_{t_{1,2}}(\rss)=2\,W_b(\rss)+W_b(\rsc)$. For the orbit of $K_{2,2,2}$ with $\nu_b=0$, these are $4+6z$ and $13+17z$, giving a size of $4+6+13+17=40$. For the orbit of $R_3$ with $\nu_b=1$, they are $5+6z$ and $14+16z$, giving a size of $5+6+14+16=41$. Overall, $81$ graphs have this SST. These are the orbit sizes given by the formulas of Connolly \textit{et al.}\ for $k=3$ and $n_i=2$~\cite{CNN2026}.

As another example, we count the orbit sizes for the SST of Fig.~\ref{Fig:normal_form_example}. The QASST shown there has $(\nu_1,\nu_2,\nu_3)=(0,1,1)$, and the algorithm gives an orbit of $5388$ graphs. The other seven invariant vectors $(0,0,0)$, $(0,0,1)$, $(0,1,0)$, $(1,0,0)$, $(1,0,1)$, $(1,1,0)$ and $(1,1,1)$ give orbits of $5186$, $5242$, $5328$, $5294$, $5296$, $5432$ and $5440$ graphs, so $42606$ graphs have this SST.

\section{Entanglement classification}
\label{sec:entanglement}
To conclude, we connect our results back to the language of quantum operations and states. By Section~\ref{sec:graphs-qasst}, the tree edges of the SST are the one-ebit bipartitions with at least two qubits on each side that no other one-ebit bipartition crosses. The SST is determined by entanglement entropies, which are invariant under local unitaries. The SST is identical for all graph states LU equivalent to a given stabilizer state, so we can call it \textit{the} SST of that state. By Theorem~\ref{thm:main}, two connected DH graph states with the same SST are LC equivalent if and only if their invariants $\nu_b$ agree at every \junction. Unlike the SST, these bits are defined through the \config of the QASST (Definition~\ref{def:nu}), and we have only proven their LC invariance (Theorem~\ref{thm:nu-invariant}). We now show that they are entanglement quantities as well, which turns the LC classification into a complete classification under LU and SLOCC operations. We also prove that bipartite entanglement is a complete invariant for DH graph states.

Before stating these results, we give some intuition for DH graph states by providing a physical interpretation of the QASST and the invariants. In the fusion picture of Section~\ref{sec:fusion}, the \junctions are the GHZ states whose qubits are all consumed by fusions, and Theorem~\ref{thm:main} assigns one bit to each of them. The SST records only the fusion tree and is the same for all $2^\beta$ orbits, so these bits are not visible from the tree itself. However, we now show that they can still be read off from the bipartite entanglement of special probe cuts.

\subsection{Probe cut entanglement}\label{sec:probe-cuts}

We have already observed the connection between the invariant and entanglement in  Section~\ref{sec:invariant}. The two orbits in the example could be distinguished by the entanglement across $A=\{1,3,5\}$, with one qubit from each neighbor of the \junction. All graph states in the orbit of $K_{2,2,2}$ carry $S_A=2$ ebits with $\nu_b=0$, and all graph states in the orbit of $R_3$ carry $S_A=3$ ebits with $\nu_b=1$.
We now generalize this result to arbitrary \junctions. Two observations motivate the general construction. The subtleties are handled in the proof.

\begin{figure}[t]
  \centering
  \scriptsize
  \def\svgwidth{\columnwidth}
  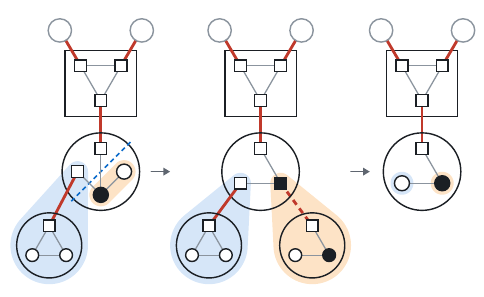
  \caption{Illustration of the probe cut and of how it can be reduced to a probe cut in a simpler graph with off-diagonal adjacency matrix $\Gamma_b$ (Theorem~\ref{thm:probe-cut}). (a)~\Ajunction $b$ with three neighbors, of which only $t_1$ is shown in detail. The graph vertices behind the chosen vertex $v_1$ form $A_1$ (blue), and the other graph vertices of the branch toward $t_1$ form $B_1$ (orange). The blue dashed line shows the split (not strong) separating $B_1$ from the rest. (b)~Splitting off $B_1$ leads to an incompatible tree edge (here dashed), but illustrates how all graph vertices in $A_1$, and equally in $B_1$, have either no neighbors or exactly the same neighbors outside their set. (c)~Removing the redundant rows and columns of $\Gamma_{AB}$, which leads to $\Gamma_b$ in the proof of Theorem~\ref{thm:probe-cut}, is equivalent to going to a simpler QASST. $A_1$ and $B_1$ are replaced by a single graph vertex each, $x_1$ and $y_1$, which encode the same connectivity. The same is done in the other branches. The probe cut entanglement $S_A$ of the graph in (a) and (b) is the same as $S_{A'}$ for $A'=\{x_1,x_2,x_3\}$ in the reduced QASST of (c), and $\nu_b$ is unchanged. The reduced QASST is star shaped and consists of the \junction and its neighbors, each now \aleafynode with exactly two graph vertices. For three neighbors, it is exactly of the type of the one \junction example in Fig.~\ref{Fig:new_invariant_example}.}
  \label{Fig:probe-reduction}
\end{figure}

First, adding a fourth \leafynode to the \junction and again taking one qubit from each, we find numerically the same relationship between $S_A$ and $\nu_b$ on every orbit. Second, imagine replacing a graph vertex of $A$, say $x_1$, by a split vertex $v_1$, and attaching an arbitrary branch behind it. This is illustrated in Fig.~\ref{Fig:probe-reduction}, read from right to left. The roles toward $b$ do not change, so $\nu_b$ remains the same.
Recall that $S_A=\operatorname{rank}\Gamma_{AB}$, where the row of a graph vertex $u\in A$ records its neighbors outside $A$. As we show in Appendix~\ref{app:entanglement}, every graph vertex in the new branch either has no neighbors outside the branch or has exactly the same neighbors outside the branch as $x_1$ did. Roughly speaking, this is because an alternating path to a graph vertex outside the branch has to go through $v_1$, which is where $x_1$ was.
We see that the attached branch only replaces the row of $x_1$ in $\Gamma_{AB}$ with rows that are zero or copies of it, which does not change its rank and hence the corresponding entanglement. The same holds for a branch attached at a graph vertex outside $A$, such as $y_1$, with columns instead of rows. Instead of choosing one graph vertex per neighbor of a \junction, we choose one vertex not facing the \junction and the entire branch behind it. This leads to the following definition, phrased in terms of the SST.

\begin{definition}[Probe cut]\label{def:probe-cut}
Let $b$ be a \junction with neighbors $t_1,\dots,t_k$ in the SST. At each $t_j$, choose any edge of the SST at $t_j$ other than the one to $b$, and let $A_j$ be the set of graph vertices on the far side of this edge, that is, in the component of the SST without this edge that does not contain $t_j$. The set $A=A_1\cup\dots\cup A_k$ is a \emph{probe cut} at $b$.
\end{definition}

If the chosen edge leads to a graph vertex of $t_j$, then $A_j$ consists of this graph vertex alone. Otherwise, it leads to a neighboring node, and $A_j$ consists of all graph vertices of its branch.
In the QASST language, this comes down to choosing any vertex $v_j$ of $Q_{t_j}$ other than the split vertex facing $b$ for each neighboring node $t_j$. If $v_j$ is a graph vertex, $A_j=\{v_j\}$. Otherwise, it is a split vertex and $A_j$ is the set of all graph vertices in the branch behind $v_j$ (not just those connected to it by an alternating path).

For each $j$, let $B_j$ be the remaining graph vertices of the branch of $b$ toward $t_j$. In the QASST language, these are the graph vertices behind the vertices of $Q_{t_j}$ other than $v_j$ and the split vertex facing $b$. Each branch of $b$ consists of $A_j$ together with $B_j$, and the complement of the probe cut $A$ is $B=B_1\cup\dots\cup B_k$ (see Fig.~\ref{Fig:probe-reduction}).

If $t_j$ is \aleafynode, the simplest choice is one of its graph vertices, so that $A_j$ is a single qubit.
In the example of Fig.~\ref{Fig:new_invariant_example}, $A=\{1,3,5\}$ is a probe cut at the \junction.

\begin{theorem}[\Junction bit as entanglement parity]\label{thm:probe-cut}
Let $\ket{G}$ be a connected DH graph state on $n \geq 3$ qubits, $b$ a \junction of its SST with $k$ neighbors, and $A$ a probe cut at $b$. Then $S_A(\ket{G})\in\{k-1,k\}$ and
\begin{equation*}
    \nu_b = S_A \bmod 2 .
\end{equation*}
Given $k$, the entanglement $S_A$ and the bit $\nu_b$ therefore determine each other. In graph terms, $\nu_b$ is the parity of the cut-rank of any probe cut. In particular, the entanglement across a probe cut at $b$ does not depend on which probe cut is chosen. We call it the \emph{probe-cut entanglement} at $b$.
\end{theorem}
\begin{proof}[Proof idea]
The full proof is given in Appendix~\ref{app:entanglement}.
It makes the motivation at the beginning of this section precise for arbitrary \junctions and neighbors $t_j$. The reason why rows and columns of $\Gamma_{AB}$ collapse is that every bipartition of the vertices of a node is a split (not necessarily strong), since each quotient graph is a clique or a star. Hence $A_j$, which lies behind the single vertex $v_j$, is one side of a split of $G$. The same is true for $B_j$. Several vertices of $t_j$ may lead into $B_j$, and they are split off together as in Fig.~\ref{Fig:probe-reduction}(b). All graph vertices of $A_j$ with a neighbor outside $A_j$ therefore have the same neighbors outside $A_j$, and likewise for $B_j$. The rows and columns within each block are redundant, and the rank of $\Gamma_{AB}$ is the same as that of the $k\times k$ matrix $\Gamma_b$, obtained by keeping the row of one vertex of each $A_i$ and the column of one vertex of each $B_j$ with a neighbor outside its set. Such vertices exist since $G$ is connected. Then $(\Gamma_b)_{ij}=1$ exactly if $G$ has an edge between $A_i$ and $B_j$. $\Gamma_b$ is the $A-B$ off-diagonal adjacency matrix of a reduced system with \ajunction and $k$ neighbors, with two graph vertices each, one representing $A_i$, one $B_i$. An example is shown in Fig.~\ref{Fig:probe-reduction}(c).

An edge between $A_i$ and $B_j$ runs inside the branch if $i=j$, and through $b$ otherwise, and we show that
\begin{align}
    (\Gamma_b)_{ij}=\,&[i=j]\,[A_i\sim B_i]\nonumber\\
    &+\,[i \neq j]\,[A_i\sim b]\;\mathrm{Adj}(Q_b)_{ij}\;[B_j\sim b].
\end{align}
Here $[A_j\sim B_j]$ records whether $A_j$ and $B_j$ are joined by an edge, $[A_j\sim b]$ and $[B_j\sim b]$ whether they have edges into other branches of $b$, and $\mathrm{Adj}(Q_b)_{ij}$ whether the split vertices of $b$ facing $t_i$ and $t_j$ are adjacent. These quantities are read off the \config of $b$ and the $t_j$, given the choice of $v_j$. These \configs determine both $\Gamma_b$ and the invariant $\nu_b$.

A case distinction on whether $b$ is a clique or a star then shows that the rank of $\Gamma_b$ is $k-1$ or $k$, with parity $\nu_b$. In particular, it does not depend on the choice of the $v_j$, i.e.\ on the probe cut chosen.
\end{proof}

Since $S_A$ is invariant under local unitaries and $A$ depends only on the SST, Theorem~\ref{thm:probe-cut} gives a second, independent proof of Theorem~\ref{thm:nu-invariant}.

The SST and the invariant vector are therefore determined by bipartite entanglement alone, and can be read off a stabilizer state without passing to a graph state. Both are also defined, and invariant, on the whole LU orbit of a DH graph state, including states that are not stabilizer states.

\subsection{Entanglement classification}\label{sec:entanglement-classification}
For stabilizer states, LU and SLOCC equivalence coincide~\cite{VdNMTNS2004}. Together with Theorem~\ref{thm:probe-cut}, the LC classification of Theorem~\ref{thm:main} therefore becomes a classification of entanglement classes.

\begin{theorem}[Entanglement classification]\label{thm:entanglement-classification}
Let $\ket{\psi}$ and $\ket{\psi'}$ be stabilizer states on the same $n\ge3$ qubits, each LC equivalent to a connected DH graph state. The following are equivalent:
\begin{enumerate}
    \item[(a)] $\ket\psi$ and $\ket{\psi'}$ are SLOCC equivalent;
    \item[(b)] they are LU equivalent;
    \item[(c)] they are LC equivalent;
    \item[(d)] they have the same SST, and the same probe-cut entanglement at every \junction;
    \item[(e)] they have the same entanglement across every bipartition.
\end{enumerate}
An SST with $\beta$ \junctions carries exactly $2^\beta$ classes, one for each pattern of probe-cut parities. Given graph state representatives with $m$ and $m'$ edges, equivalence is decided in $O(n+m+m')$ time, and for equivalent states, single-qubit Cliffords relating the two graph states are computed in $O(n^2)$ time.
\end{theorem}
\begin{proof}
(c)$\Rightarrow$(b)$\Rightarrow$(a) is immediate, (a)$\Rightarrow$(b) is \cite{VdNMTNS2004}, (b)$\Rightarrow$(e) holds because entropies are LU invariant~\cite{NielsenChuang2000}, and (e)$\Rightarrow$(d) because the SST is determined by the entanglement. For (d)$\Rightarrow$(c), let $G$ and $G'$ be the graph representatives of $\ket\psi$ and $\ket{\psi'}$. They have the same SST and, by Theorem~\ref{thm:probe-cut}, the same invariant vector, so they are \locallyequivalent by Theorem~\ref{thm:main}(i). Since \localcomp realizes LC equivalence of graph states~\cite{VdN2004graphical}, $\ket{G}$ and $\ket{G'}$ are LC equivalent, and the same holds for $\ket\psi$ and $\ket{\psi'}$. The count is Theorem~\ref{thm:main}(ii), with the classes labeled by Theorem~\ref{thm:probe-cut}. The algorithms are Theorem~\ref{thm:main}(iii) and (iv). The sequence of $O(n)$ \localcomps at the graph level is computed in $O(n^2)$ time. The \localcomp at $u$ is realized by $e^{-i\pi X_u/4}\prod_{v\in N_u}e^{i\pi Z_v/4}$, where $N_u$ is the neighborhood of $u$ in the current graph. It is read off the current QASST in $O(n)$ time, so the product of these unitaries is computed in $O(n^2)$ time.
\end{proof}

\begin{remark}[Disconnected states]
\label{rem:disconnected-ent}
Theorem~\ref{thm:entanglement-classification} extends to states that are LC equivalent to DH graph states whose graphs need not be connected, in the same way as Theorem~\ref{thm:main} in Remark~\ref{rem:disconnected}. Condition (d) then reads: the two states have the same components, and on each component the same SST and the same probe-cut entanglement at every \junction. For a graph state $\ket{G}$, $S_A=0$ exactly when $A$ is a union of components of $G$, so the entanglement determines the components. For $A$ inside a component $C$, no edge leaves $C$, so the cut-rank of $A$ in $G$ equals its cut-rank in $G[C]$, and $S_A$ is the entanglement of $A$ in the graph state of $C$. The SST and the probe-cut entanglement of every component can therefore be read off the entanglement of the whole state, and the equivalence of (a)--(e) follows from Theorem~\ref{thm:entanglement-classification} on each component with at least three qubits; smaller components have a single class (Remark~\ref{rem:disconnected}). The classes are labeled by the parity patterns at all \junctions of all components together.
The classification therefore holds for all stabilizer states of entanglement width at most one (Section~\ref{sec:graphs-qasst}).
\end{remark}

\begin{remark}[LU $=$ LC]
The equivalence (b)$\Leftrightarrow$(c) also follows from LU $=$ LC for all circle graph states~\cite{Hahn2026circle}, since DH graphs are circle graphs~\cite{Bouchet1988Trees}. Here it follows from the invariance of bipartite entanglement together with Theorems~\ref{thm:main} and~\ref{thm:probe-cut}, which provides an independent proof for DH graph states.
\end{remark}

In general, bipartite entanglement does not determine the LU or LC class. Bouchet previously conjectured that the cut-rank function determines local equivalence~\cite{Bouchet1990,FonDerFlaass1996,KimOum2024}, which was subsequently disproved by Fon-Der-Flaass~\cite{FonDerFlaass1996}. The smallest counterexample has nine vertices~\cite{KimOum2024}. However, the conjecture was shown to hold for bipartite graphs~\cite{Seymour1988,KimOum2024}. Corollary~\ref{cor:bouchet-dh} shows that this also holds for DH graphs and that only $\beta$ entropies beyond the SST suffice.

\begin{corollary}[Bouchet's conjecture for DH graphs]
\label{cor:bouchet-dh}
Let $G$ be a DH graph and $H$ a graph on the same vertex set with the same cut-rank function. Then $G$ and $H$ are locally equivalent.
\end{corollary}
\begin{proof}
The rank-width of a graph is determined by its cut-rank function~\cite{Oum2005}, so $H$ has the rank-width of $G$, which is at most $1$. Graphs of rank-width at most $1$ are exactly the DH graphs~\cite{Oum2005}, so $H$ is a DH graph. The cut-rank of a vertex set is the entanglement of the graph state across it, so $\ket{G}$ and $\ket{H}$ have the same entanglement across every bipartition. By Theorem~\ref{thm:entanglement-classification} and Remark~\ref{rem:disconnected-ent}, they are LC equivalent, and so $G$ and $H$ are locally equivalent (Section~\ref{sec:intro_quantum_to_qasst}).
\end{proof}

\section{Conclusion and outlook}
\label{sec:conc}

Using connections among graphs, stabilizer states, and local operations on both, we have obtained a complete SLOCC classification of stabilizer states with entanglement width at most one.
The core of the proof is a corresponding structural classification of all \localcomporbits of labeled distance-hereditary (DH) graphs.
We build on the canonical split decomposition, in which the orbits have a clear interpretation in terms of local invariants. Each \junction in the split decomposition carries one bit, and a strong split tree with $\beta$ \junctions carries exactly $2^\beta$ orbits. Such structural classifications were previously known only for a few families of graphs, most of them small subfamilies of DH graphs.
We have also shown that each bit is the parity of the entanglement entropy across a probe cut, so the multipartite entanglement classes of DH graph states are fully determined by bipartite entanglement alone.
This also gives an independent proof that LU and LC equivalence coincide for these states, which is known more generally for circle graph states~\cite{Hahn2026circle}. In graph terms, a DH graph is locally equivalent to every graph with the same cut-rank function, which proves a conjecture of Bouchet~\cite{Bouchet1990} for DH graphs that is false in general~\cite{FonDerFlaass1996}.
Finally, our algorithms decide equivalence of two DH graphs in $O(n+m)$ time, compared with $O(n^4)$ in general~\cite{Bouchet1991}, find \localcomp sequences between equivalent graphs, and count orbit sizes with $O(n)$ arithmetic operations.

Note that we have classified the orbits of \emph{labeled} graphs, i.e.\ the entanglement classes of states with labeled qubits.
This is natural in the setting of quantum networks, where each qubit is held by a fixed party, and where DH graph states such as GHZ and repeater graph states are key resources.
Another related notion is obtained by forgetting the labels, i.e.\ classifying the classes up to permutations of the qubits or graph vertices.
This perspective is more natural when describing which inequivalent forms of $n$-qubit entanglement can exist.
Local equivalence of graphs is also sometimes defined as equivalence under relabeling and \localcomp~\cite{DanielsenParker2006}.
While we have only described the labeled case, we believe the classes up to relabeling can be derived from our classification. Consider the QASST and, for each node, discard the \config and knowledge about which graph vertices were in it. Only assign each node a single color: the number of graph vertices for \leafynodes and $(0,\nu_b)$ for every \junction $b$. This yields a node-colored tree. We conjecture that deciding local equivalence of two graphs up to relabeling of the graph vertices should then reduce to deciding whether their node-colored trees are related by a color-preserving isomorphism, i.e.\ a bijection between the nodes of the two trees that preserves adjacency and color.
This should work since a relabeling only renames the graph vertices. It changes neither the shape of the SST nor the roles, so each invariant stays attached to its \junction, and only the order of $\nu_1,\dots,\nu_\beta$ in the normal rooting changes. For trees, such an isomorphism can be found in linear time by adapting~\cite{AHU1974}, as used e.g. in Ref.~\cite{ADKK2012}.

Our classification opens up multiple other research directions. First, and as discussed in the introduction, this classification presents a first step in the vertex-minor problem, and we will present progress on this problem for DH graphs in a follow-up work~\cite{VM2027}.
A second application is the problem of finding minimal edge representatives, which minimize the number of entangling gates in the standard preparation of the state. Although the normal form aims at preparing as many graph-vertex-centered stars as possible, it does not minimize the edges in general.
We believe that the orbit counting algorithm can be adapted to find such minimal edge representatives. Each subtree passes up the minimal number of edges that are fully contained within the subtree, rather than the number of \configs, and is additionally sorted by how many of its graph vertices reach the parent node via alternating paths.
Finally, a natural direction is an extension to non-DH graphs with higher rank-width. Even for graphs whose split decomposition contains prime nodes, we expect that our proof of invariance for $\nu_b$ still holds for all \junctions that have no prime neighbors. With prime neighbors, the definition breaks down. It is then an interesting question how the orbits of the quotient graph of a prime node interact with the surrounding non-prime nodes. We leave this for future work.

\begin{acknowledgments}
This work was partially funded by the Deutsche Forschungsgemeinschaft (DFG, German Research Foundation) -- SCHM 1031/16-1.
\end{acknowledgments}

\section*{AI Use Disclosure}
The research direction and the core ideas are the authors'.
We used Claude Code by Anthropic (mainly Opus 5.5 and earlier versions), and to a minor extent also chat-based OpenAI models (Terra and Sol), to help with some of the derivations, numerical tests, proof checking, literature search, and editing and drafting of text.
The reference Python implementation~\cite{HallerCode2026} was written by Claude Code and checked in detail by us.
We reviewed and revised in detail all AI-assisted material and take full responsibility for the content.

\appendix
\section{Proofs}
\label{app:proofs}

In this Appendix, we present details of the proofs used throughout this work.

\subsection{Proofs for Section~\ref{sec:normal-form}}
\label{app:normal-form}

\begin{proof}[Proof of Proposition~\ref{prop:nf-properties}] (Normal form properties).

\emph{Well defined and unique.} Every node other than the root is either a \free child or the \pinned child of its parent, so it suffices that each rule of Definition~\ref{def:normal-form} assigns a single \config. The root and the \free children are put in star normal form, the star centered at the \anchor, which exists by Section~\ref{sec:normal-form}. The \pinned child $c$ of \ajunction $\tnode$ is treated after $\tnode$, its parent and its \free children, so their \configs are assigned. By Corollary~\ref{cor:last_branch_pinned}, exactly one compatible role of $c$ toward $\tnode$ realizes $\nu_\tnode$, and its role normal form is a single \config. Every step uses only the SST, its normal rooting and $\nu$, so $s_\nu$ is unique.

\emph{Compatible.} The edge to a \pinned child is compatible by construction. A \free child $c$ is in star normal form, whose center is not the split vertex facing the parent, so it has role $\rss$ toward its parent $\tnode$. Moreover, $\tnode$ does not face $c$: it is a clique, the star facing its own parent, a star centered at a graph vertex, or \ajunction in star normal form, which faces its \pinned child. So $\role{\tnode}{c}\in\{\stC,\rss\}$, and both are compatible with $\rss$.

\emph{Invariant vector.} Let $b$ be \ajunction with \pinned child $c$. The invariant $\nu_b$ depends only on the \configs of $b$ and its neighbors. When $c$ is assigned, the \configs of $b$ and of its other neighbors are final, and $c$ receives the role toward $b$ that makes the bits at $b$ sum to $\nu_b$. It follows that the invariant vector of $s_\nu$ is $\nu$.

\emph{The remaining statements.} By definition, $\mathcal{N}$ is the image of $\nu\mapsto s_\nu$, and the map is injective because $s_\nu$ has invariant vector $\nu$, so it is a bijection and $|\mathcal{N}|=2^\beta$. Each $s_\nu$ is compatible, so it is the QASST of a DH graph with this SST (Section~\ref{sec:graphs-qasst}). By Corollary~\ref{cor:nu-lc-invariant}, graphs with different invariant vectors are not \locallyequivalent, so the $2^\beta$ normal forms lie in pairwise different orbits, and the SST carries at least $2^\beta$ \localcomporbits.
\end{proof}

\begin{proof}[Proof of Theorem~\ref{thm:wave-cancellation-main}] (Wave cancellation).

We consider two \localcomp waves that cross the same tree edge into the branch $B$ behind it, entering either at the same split vertex of the node $\tnode$ of $B$ at this edge or starting at the same graph vertex $u$. %
Both waves enter node $\tnode$ at the same vertex $v_0$: either the split vertex of $\tnode$ at the tree edge they cross, or $u$ itself. In the first case, $B$ is joined to the rest of the SST only by this tree edge, so a wave enters $B$ only at $\tnode$. In the second case, both waves start at $\tnode$. A wave never leaves a node through the vertex at which it entered, since it leaves through the split vertices adjacent to that vertex (Lemma~\ref{lem:wave-roles}). Inside $B$, it therefore moves away from $\tnode$. It enters a node $\tnodeb\neq\tnode$ only from its neighbor on the path to $\tnode$, at the split vertex facing that neighbor, and it visits every node of $B$ at most once.

For a node $\tnodeb$ of $B$, let $d(\tnodeb)$ be its distance from $\tnode$ in the SST, and let $Q_\tnodeb$ be its quotient graph right before the first wave, i.e.\ with \config $s_0(\tnodeb)$. Call $\tnodeb$ \emph{reachable} if no node on the path in the SST from $\tnode$ to $\tnodeb$, including $\tnode$ and $\tnodeb$, is disturbed. These are the nodes of the statement. We next show how wave cancellation can be proved by induction.

\emph{Local step.} Let $\tnodeb$ be a node of $B$ that is not disturbed, i.e.\ $s_2(\tnodeb)=s_1(\tnodeb)$. If neither wave enters $\tnodeb$, the first wave does not change it, so $s_2(\tnodeb)=s_1(\tnodeb)=s_0(\tnodeb)$, and the second wave does not change it either. If both waves enter $\tnodeb$ at the same vertex $v$, the first wave finds $Q_\tnodeb$, leaves $Q_\tnodeb\ast v$ behind, and leaves $\tnodeb$ through the split vertices in $N_{Q_\tnodeb}(v)$. Since $\tnodeb$ is not disturbed, the second wave finds $Q_\tnodeb\ast v$. Since $N_{Q_\tnodeb\ast v}(v)=N_{Q_\tnodeb}(v)$, the second wave leaves $\tnodeb$ through the same split vertices as the first. Since \localcomp is an involution, it leaves $(Q_\tnodeb\ast v)\ast v=Q_\tnodeb$ behind. In both cases, $s_3(\tnodeb)=s_0(\tnodeb)$, and the two waves leave $\tnodeb$ through the same split vertices, or neither leaves it.

\emph{Induction.} We show by induction on the distance $d$ that every reachable node $\tnodeb$ with $d(\tnodeb)=d$ is entered by both waves at the same vertex, or by neither. By definition, reachable nodes are also not disturbed. By the local step, then $s_3(\tnodeb)=s_0(\tnodeb)$. For $d=0$, $\tnodeb=\tnode$ is entered by both waves at $v_0$. For $d\to d+1$, let $\tnodeb$ be reachable with $d(\tnodeb)=d+1$, and let $\tnode''$ be its neighbor on the path to $\tnode$. Then $d(\tnode'')=d$, and $\tnode''$ is reachable, since its path to $\tnode$ is part of the path from $\tnodeb$ to $\tnode$. By the induction hypothesis and the local step, either the two waves leave $\tnode''$ through the same split vertices, or neither leaves it. Since a wave enters $\tnodeb$ only from $\tnode''$, at the split vertex facing $\tnode''$, either neither wave enters $\tnodeb$, or both enter it at this vertex. By the local step at $\tnodeb$, $s_3(\tnodeb)=s_0(\tnodeb)$.

So $s_3(\tnodeb)=s_0(\tnodeb)$ on every reachable node $\tnodeb$, including those that neither wave enters. If no node of $B$ is disturbed, every node of $B$ is reachable.
\end{proof}

\subsection{Proofs for Section~\ref{sec:classification}}
\label{app:classification}

We prove Proposition~\ref{prop:orbit-size} (Orbit size), using the notation of Section~\ref{sec:classification}. Fix the SST in its normal rooting and a vector $\nu$, with one prescribed value $\nu_b$ for every \junction $b$. A \config of the subtree of a node $\tnode$ assigns a \config to every node of this subtree. We call it \emph{admissible} if every tree edge between two nodes of the subtree is compatible and every \junction $b$ strictly below $\tnode$ has invariant $\nu_b$. All neighbors of such \ajunction lie in the subtree, so its invariant is determined by the \config of the subtree.

\emph{Counting.} Let $\tnode$ be a node other than the root, with parent $p$. For a role $r$ and a parity $\varepsilon$, let $D_\tnode(r,\varepsilon)$ be the number of admissible \configs of the subtree of $\tnode$ with $\role{\tnode}{p}=r$ and $\sum_{c}\nubit{c}{\tnode} \bmod 2=\varepsilon$, where $c$ runs over the children of $\tnode$. Now let $c$ be a child of any node $\tnode$. For a role $q$ and a bit $\delta$, let $W_c(q,\delta)$ be the number of admissible \configs of the subtree of $c$ such that, if $\tnode$ has role $q$ toward $c$, the edge $\{\tnode,c\}$ is compatible and has bit $\nubit{c}{\tnode}=\delta$, and if $c$ is \ajunction, its invariant is $\nu_c$. As in Section~\ref{sec:classification}, we write both counts as the polynomials $D_\tnode(r)=D_\tnode(r,0)+D_\tnode(r,1)\,z$ and $W_c(q)=W_c(q,0)+W_c(q,1)\,z$.

\begin{lemma}[Counts of a subtree]
\label{lem:count-D}
Let $\tnode$ be a node other than the root, with children $c_1,\dots,c_{K_\tnode}$ and $L_\tnode$ graph vertices. Then
\begin{align}
    D_\tnode(\stC) &= \bigconv_{i} W_{c_i}(\stC), \\
    D_\tnode(\rsc) &= \bigconv_{i} W_{c_i}(\rss), \\
    D_\tnode(\rss) &= L_\tnode \bigconv_{i} W_{c_i}(\rss) \;+\; \sum_{j} W_{c_j}(\rsc) \conv \bigconv_{i\neq j} W_{c_i}(\rss),
\end{align}
where an empty product is $1$ and an empty sum is $0$.
\end{lemma}
\begin{proof}
An admissible \config of the subtree of $\tnode$ can be split into \textit{any} \config on $\tnode$ and \textit{admissible} \configs on the subtrees of its children $c_i$, which satisfy the following two extra conditions: every tree edge $\{\tnode,c_i\}$ must be compatible, and every child $c_i$ that is \ajunction must have invariant $\nu_{c_i}$ equal to the prescribed value. Together with the admissibility of the children's subtrees, this covers every \junction strictly below $\tnode$.

We first fix \aconfig of $\tnode$, which then fixes $q_i=\role{\tnode}{c_i}$ for all children and the role $r$ of $\tnode$ towards its parent $p$. Given $q_i$, both extra conditions above for $c_i$ depend only on the \config of the subtree of $c_i$: the compatibility of $\{\tnode,c_i\}$ depends on $q_i$ and $\role{c_i}{\tnode}$, and the invariant of $c_i$ depends on the bits of its own children and on the bit $\nubit{\tnode}{c_i}$, which is fixed by $q_i$ and $\role{c_i}{\tnode}$. The number of admissible \configs on each subtree of a child with the two extra conditions is $W_{c_i}(q_i,\delta_i)$ summed over both $\delta_i$ by definition, where $\delta_i=\nubit{c_i}{\tnode}$ is the bit that $c_i$ contributes to $\tnode$. Since those subtree \configs can be chosen independently, the counts multiply. In $W_{c_i}(q_i)=W_{c_i}(q_i,0)+W_{c_i}(q_i,1)\,z$ the power of $z$ is the bit $\delta_i$, and $\conv$ multiplies the counts while adding the powers of $z$ modulo~$2$. The polynomial product $\bigconv_{i} W_{c_i}(q_i)$ therefore records those counts sorted by
\begin{equation}
\varepsilon = \sum_{i}\delta_i \bmod 2 = \sum_{c}\nubit{c}{\tnode} \bmod 2.
\end{equation}

This procedure returns the count for a given \config on $\tnode$. Counting all admissible \configs of the subtree of $\tnode$ with role $r$ towards $p$, again sorted by $\varepsilon$, now requires summing over all possible \configs of $\tnode$ realizing $r$. Overall one finds
\begin{align}
    D_\tnode(r)=\sum_{s\,:\,r(s)=r}\ \bigconv_{i} W_{c_i}\bigl(q_i(s)\bigr),
\end{align}
where $s$ runs over the \configs of $\tnode$, and $r(s)=\role{\tnode}{p}$ and $q_i(s)=\role{\tnode}{c_i}$ are the roles that the \config $s$ gives toward the parent and toward the child $c_i$.

It remains to read off from Table~\ref{tab:node-configs} the \configs $s$ of the node $\tnode$ that realize each role $r$, and which roles $q_i(s)$ they give. The clique is the only \config with $r(s)=\stC$, and it has $q_i(s)=\stC$ for all $i$, leading to the formula for $D_\tnode(\stC)$. The star at the parent is the only \config with $r(s)=\rsc$, and it has $q_i(s)=\rss$ for all $i$, leading to the formula for $D_\tnode(\rsc)$. The \configs with $r(s)=\rss$ are the $L_\tnode$ stars at a graph vertex, which have $q_i(s)=\rss$ for all $i$, and the star at each child $c_j$, which has $q_j(s)=\rsc$ and $q_i(s)=\rss$ for $i\neq j$. Together these lead to the formula for $D_\tnode(\rss)$.

If $\tnode$ has no children, its subtree consists of $\tnode$ alone. Every \config of $\tnode$ is then admissible, and $\varepsilon=0$, since there are no bits of children to add. The \configs are the clique, the star at the parent and the $L_\tnode$ stars at a graph vertex, so $D_\tnode(\stC)=D_\tnode(\rsc)=1$ and $D_\tnode(\rss)=L_\tnode$, all with $\varepsilon=0$. The formulas give the same, since every product over the children is empty and equals $1$, and the sum over $j$ is empty and equals $0$.
\end{proof}

\begin{lemma}[Passing counts upward]
\label{lem:count-W}
Let $c$ be a child of $\tnode$, $q$ a role and $\delta$ a bit. Fixing $\role{\tnode}{c}=q$ and $\nubit{c}{\tnode}=\delta$ uniquely fixes a compatible role $r=\role{c}{\tnode}$ and the bit $\sigma=\nubit{\tnode}{c}$ as:
\begin{center}
\begin{tabular}{c|cc|cc|cc}
    $q$ & \multicolumn{2}{c|}{$\stC$} & \multicolumn{2}{c|}{$\rsc$} & \multicolumn{2}{c}{$\rss$}\\
    $\delta$ & $0$ & $1$ & $0$ & $1$ & $0$ & $1$\\\hline
    $r$ & $\rsc$ & $\rss$ & $\rsc$ & $\stC$ & $\stC$ & $\rss$\\
    $\sigma$ & $1$ & $0$ & $0$ & $0$ & $1$ & $1$
\end{tabular}
\end{center}
For the counts, this implies
\begin{align*}
    W_c(q,\delta)=
    \begin{cases}
        D_c\bigl(r,\ \nu_c + \sigma\bigr) & \text{if $c$ is \ajunction},\\[4pt]
        D_c(r,0)+D_c(r,1) & \text{otherwise}.
    \end{cases}
\end{align*}
\end{lemma}

\begin{proof}
Let $\tnode$ have role $q$ toward $c$. The two bits at the edge $\{\tnode,c\}$ and whether this edge is compatible depend only on $q$ and on the role of $c$ toward $\tnode$. By Lemma~\ref{lem:two-roles}, applied at $\tnode$, the two roles of $c$ compatible with $q$ have different bits $\nubit{c}{\tnode}$, so exactly one of them has $\nubit{c}{\tnode}=\delta$, call it $r$. This fixes the row $r$ of the table. The bit $\sigma=\nubit{\tnode}{c}$ is then fixed by $q$ and $r$ through Definition~\ref{def:nu}, which gives the row $\sigma$. So $\sigma$ is not an extra condition on the \config of the subtree of $c$, since it is the same for all \configs with $\role{c}{\tnode}=r$.

A \config of the subtree of $c$ is therefore counted by $W_c(q,\delta)$ exactly if it is admissible, has $\role{c}{\tnode}=r$, and gives $c$ the invariant $\nu_c$ if $c$ is \ajunction. The first two conditions are those of $D_c(r,\cdot)$, so the \configs satisfying them are counted by $D_c(r,0)+D_c(r,1)$, split by the parity $\varepsilon$ of the bits of the children of $c$. If $c$ is \aleafynode, there is no third condition, so all of them count. This gives the second case. If $c$ is \ajunction, its neighbors are its children and $\tnode$. The bits of the children add up to $\varepsilon$, and $\tnode$ contributes $\sigma$, so the invariant of $c$ is $\varepsilon+\sigma \bmod 2$. It equals $\nu_c$ exactly if $\varepsilon=\nu_c+\sigma \bmod 2$, so exactly the \configs counted by $D_c(r,\nu_c+\sigma)$ count, which gives the first case.
\end{proof}

\begin{proof}[Proof of Proposition~\ref{prop:orbit-size}] (Orbit size.)

\emph{Reduction to counting \configs.} The graphs with a given SST correspond one-to-one to the compatible \configs on it (Section~\ref{sec:graphs-qasst}), and the invariant vector is a function of the \config (Definition~\ref{def:nu}). From the QASST of $G$ we read off $\SST(G)$ and its \config, and compute the invariant vector $\nu$ of $G$ in $O(n)$ time (proof of Theorem~\ref{thm:main}(iii)). By Theorem~\ref{thm:main}(i), the \localcomporbit of $G$ consists exactly of the graphs with SST $\SST(G)$ and invariant vector $\nu$. So its size is the number of compatible \configs on $\SST(G)$ with invariant vector $\nu$. We now show that the sweep computes exactly this number.

\emph{Correctness.} With this $\nu$, the sweep treats every child before its parent and computes $W_c$ from $D_c$ by Lemma~\ref{lem:count-W} and $D_\tnode$ from the $W_c$ of the children by Lemma~\ref{lem:count-D}. By induction from the bottom up, every computed quantity is the count that we defined above. In the normal rooting, the root holds a graph vertex, so every \junction lies strictly below it. An admissible \config of the subtree of the root is therefore a compatible \config on the whole SST with invariant vector $\nu$. The proof of Lemma~\ref{lem:count-D} up to the count for a given \config of $\tnode$ does not use the parent, so it applies directly to the root: for every \config $s$ of the root, $\bigconv_i W_{c_i}(q_i(s))$, with $q_i(s)$ the role of the root toward its child $c_i$, counts the admissible \configs of the subtree of the root that have $s$ at the root, sorted by the parity $\varepsilon$ of the bits of the children. The rest of that proof sums these products over the \configs $s$ with a given role $r(s)$ toward the parent. The root has no parent, so instead we sum over the \configs in which the root is a clique and over those in which it is a star. Of the \configs in Table~\ref{tab:node-configs}, only the star at the parent does not exist at the root. The clique is therefore the only \config summed over for $r=\stC$ in the proof of Lemma~\ref{lem:count-D}. The stars of the root are centered at a graph vertex or at a child, and are exactly the \configs summed over for $r=\rss$, with the same roles $q_i(s)$. So the two sums are given by the formulas for $D_\tnode(\stC)$ and $D_\tnode(\rss)$, with the children of the root. We denote them by $D_{\text{root}}(\stC)$ and $D_{\text{root}}(\rss)$: their coefficients $D_{\text{root}}(\stC,\varepsilon)$ and $D_{\text{root}}(\rss,\varepsilon)$ count the admissible \configs of the subtree of the root in which the root is a clique and a star, respectively, and the bits of its children add up to $\varepsilon$. The root has no invariant, so both parities count, and the number of admissible \configs of the subtree of the root is
\begin{equation}
    D_{\text{root}}(\stC,0)+D_{\text{root}}(\stC,1)+D_{\text{root}}(\rss,0)+D_{\text{root}}(\rss,1).
\end{equation}
This is the number of compatible \configs on $\SST(G)$ with invariant vector $\nu$, so by the reduction above it is the size of the \localcomporbit of $G$.

\emph{Without the invariant.} Define $\widetilde D_\tnode$ and $\widetilde W_c$ as $D_\tnode$ and $W_c$, but without any condition on invariants. The proof of Lemma~\ref{lem:count-D} applies unchanged, also at the root, and the proof of Lemma~\ref{lem:count-W} gives $\widetilde W_c(q,\delta)=\widetilde D_c(r,0)+\widetilde D_c(r,1)$ for every child $c$. The same sum of the four numbers $\widetilde D_{\text{root}}(\stC,\varepsilon)$ and $\widetilde D_{\text{root}}(\rss,\varepsilon)$ is then the number of compatible \configs on the SST, which is the number of DH graphs with this SST (Section~\ref{sec:graphs-qasst}).

\emph{Number of operations.} Reading off $\SST(G)$, its \config and $\nu$ from the QASST takes $O(n)$ time, as noted above. Each product $\conv$ takes a constant number of arithmetic operations. Computing $W_c$ from $D_c$ by Lemma~\ref{lem:count-W} takes a constant number of operations, since each of the six values $W_c(q,\delta)$ is an entry of $D_c$ or the sum of two. Computing $D_\tnode$ from the $W_{c_i}$ of the $K_\tnode$ children by Lemma~\ref{lem:count-D} takes $O(K_\tnode+1)$ operations. The products $\bigconv_i W_{c_i}(\stC)$ and $\bigconv_i W_{c_i}(\rss)$ take $O(K_\tnode)$ products. The sum over $j$ needs the $K_\tnode$ products $\bigconv_{i\neq j}W_{c_i}(\rss)$, which would take $O(K_\tnode^2)$ products if computed one by one. Instead, we compute the prefix products $P_j=\bigconv_{i\le j}W_{c_i}(\rss)$ and the suffix products $S_j=\bigconv_{i\ge j}W_{c_i}(\rss)$ for all $j$, which takes $O(K_\tnode)$ products. Since $\conv$ is commutative and associative, $\bigconv_{i\neq j}W_{c_i}(\rss)=P_{j-1}\conv S_{j+1}$, with $P_0=S_{K_\tnode+1}=1$, so each term of the sum takes one further product. The same holds at the root. The sweep computes $D_\tnode$ once for every node and $W_\tnode$ once for every node other than the root, so it takes $O\bigl(\sum_\tnode (K_\tnode+1)\bigr)$ operations. Every node other than the root is a child of exactly one node, so $\sum_\tnode K_\tnode=N-1$ on an SST with $N$ nodes, and the sweep takes $O(N)$ operations. Since $N\le n-2$ (proof of Theorem~\ref{thm:normal-form}), this is $O(n)$.

\emph{Upper bound.} Every number computed by the sweep, including the coefficients of the prefix and suffix products, counts \configs of a set of disjoint subtrees. It is therefore at most the number of \configs on the whole SST, compatible or not. A node $\tnode$ has $|V_\tnode|+1$ \configs, the clique and a star centered at each of its vertices, so every number is at most $\prod_\tnode(|V_\tnode|+1)\le 2^{\sum_\tnode|V_\tnode|}$, since $x+1\le 2^x$ for every integer $x\ge 1$. Each graph vertex lies in one node, and each of the $N-1$ tree edges gives two split vertices, so $\sum_\tnode|V_\tnode|=n+2(N-1)\le 3n$. All numbers therefore have $O(n)$ bits.
\end{proof}

\subsection{Proofs for Section~\ref{sec:entanglement}}
\label{app:entanglement}

We prove Theorem~\ref{thm:probe-cut} (Junction bit as entanglement parity).
We first formalize some notions that will be relevant when defining the probe cut.
Throughout, $(\SST,s)$ is the QASST of $G$. For a vertex $w$ of a node $\tnode$, the graph vertices \emph{behind} $w$ are $w$ itself if $w$ is a graph vertex, and all graph vertices in the branch behind $w$ if $w$ is a split vertex. Additionally, we write $R(w)$ for the set of graph vertices that $w$ represents.

\begin{lemma}[Behind and represented]
\label{lem:behind}
Let $w$ be a vertex of a node $\tnode$.
\begin{enumerate}
    \item Every graph vertex lies behind exactly one vertex of $\tnode$.
    \item Every graph vertex in $R(w)$ lies behind $w$. If $w$ is a graph vertex, $R(w)=\{w\}$.
    \item $R(w)\neq\emptyset$.
\end{enumerate}
\end{lemma}
\begin{proof}
An alternating path repeats no vertex, so it crosses every tree edge at most once. Since the SST is a tree, it therefore never returns to a node it has left, and the nodes met form a path in the SST.

(1) A node $\tnode$ of the QASST is an internal node of its SST. Removing it from the SST leaves its graph vertices as single leaves and the branches behind its split vertices. Every graph vertex lies in exactly one of these parts, and each part consists of the graph vertices behind one vertex of $\tnode$.

(2) If $w$ is a graph vertex, it represents only itself by definition. If $w$ is a split vertex, an alternating path from $w$ that starts with the tree edge of $w$ enters the branch behind $w$, and stays in it by the observation above, so it ends at a graph vertex behind $w$.

(3) This follows from Lemma~\ref{lem:delivery}.
\end{proof}

\begin{lemma}[Adjacency through a node]
\label{lem:through-node}
Let $w\neq w'$ be vertices of a node $\tnode$. Let $u$ be a graph vertex behind $w$, and $u'$ a graph vertex behind $w'$. Then $u$ and $u'$ are adjacent in $G$ if and only if $u\in R(w)$, $u'\in R(w')$, and $w$ and $w'$ are adjacent in $Q_\tnode$. In particular, a graph vertex $u$ behind $w$ has no neighbor that is not behind $w$ if $u\notin R(w)$, and these neighbors are $\bigsqcup_{w'\in N_{Q_\tnode}(w)}R(w')$ if $u\in R(w)$.
\end{lemma}
\begin{proof}
Let $u$ and $u'$ be adjacent in $G$. Let $P$ be an alternating path between them. The nodes of $P$ form the path in the SST from the node of $u$ to the node of $u'$. If $w$ is a split vertex, this path leaves the branch behind $w$ through the tree edge of $w$, so $P$ passes through $w$. If $w$ is a graph vertex, $w=u$ lies on $P$. In the same way, $w'$ lies on $P$. Since $P$ meets $\tnode$ only once and two internal edges are never consecutive, its vertices in $\tnode$ are exactly $w$ and $w'$, joined by an internal edge, so $w$ and $w'$ are adjacent in $Q_\tnode$. The part of $P$ from $u$ to $w$ shows $u\in R(w)$, and the part from $w'$ to $u'$ shows $u'\in R(w')$.

Conversely, let $u\in R(w)$, $u'\in R(w')$, and let $w$ and $w'$ be adjacent in $Q_\tnode$. Take an alternating path from $u$ to $w$ that ends with the tree edge of $w$ (the trivial path if $u=w$), and one from $w'$ to $u'$ that starts with the tree edge of $w'$ (the trivial path if $u'=w'$). Joined by the internal edge $ww'$, they form an alternating path from $u$ to $u'$. The edges alternate at $w$ and $w'$, and no vertex repeats since apart from $w$ and $w'$, the two paths lie in the branches behind $w$ and behind $w'$, which are disjoint and do not contain $\tnode$.

The second sentence of the lemma follows from the first. By Lemma~\ref{lem:behind}(1), a graph vertex $u'$ that is not behind $w$ lies behind exactly one other vertex $w'$ of $\tnode$, and it is a neighbor of $u$ exactly if $u\in R(w)$, $u'\in R(w')$, and $w'\in N_{Q_\tnode}(w)$. So if $u\notin R(w)$, then $u$ has no neighbor that is not behind $w$. If $u\in R(w)$, these neighbors are the graph vertices in $R(w')$ for $w'\in N_{Q_\tnode}(w)$. By Lemma~\ref{lem:behind}(2), $R(w')$ lies behind $w'$, so these sets are disjoint and contain no vertex behind $w$.
\end{proof}

\begin{lemma}[Sides of a node]
\label{lem:node-side}
Let $\tnode$ be a node, $W\subseteq V_\tnode$, and $X$ the set of graph vertices behind the vertices in $W$. Then all graph vertices in $X$ that have a neighbor outside $X$ have the same neighbors outside $X$.
\end{lemma}
\begin{proof}
Within $Q_\tnode$, the vertices of $W$ with a neighbor outside $W$ all have the same neighbors outside $W$. In a clique, these neighbors are all of $V_\tnode\setminus W$. In a star whose center lies in $W$, only the center has neighbors outside $W$. In a star whose center lies outside $W$, every vertex of $W$ is a leaf whose only neighbor is the center. Let $M$ be this common set of neighbors. Now let $u\in X$ lie behind $w\in W$. By Lemma~\ref{lem:through-node}, the neighbors of $u$ that are not behind $w$ are the graph vertices in the sets $R(w')$ for the vertices $w'$ adjacent to $w$ if $u\in R(w)$, and there are none otherwise. By Lemma~\ref{lem:behind}(1)--(3), such a set $R(w')$ lies outside $X$ exactly if $w'\notin W$. So if $u$ has a neighbor outside $X$, then $w$ has a neighbor outside $W$, and the neighbors of $u$ outside $X$ are the graph vertices in $\bigsqcup_{w'\in M}R(w')$, independently of $u$.
\end{proof}
The lemma reflects that every bipartition of the vertices of a node into two non-empty parts is a split of its quotient graph, a clique or a star, and that such a split transfers to $G$: here $X$ and its complement are the two sides of a split of $G$, and the lemma is the defining property of a split.

We next consider the cut-rank of a probe cut, for which we again first introduce some notation that helps to track the connectivity of the graph.

\emph{Notation at the \junction.} Let $b$ be \ajunction with neighbors $t_1,\dots,t_k$. For each $j$, let $p_j\in V_{t_j}$ be the split vertex of $t_j$ facing $b$, and $q_j\in V_b$ the split vertex of $b$ facing $t_j$, so that $p_j$ and $q_j$ are joined by a tree edge. If the QASST is rooted at $b$, then $p_j$ is the split vertex facing the parent, as $p$ in Algorithm~\ref{alg:normal-form}. A probe cut chooses a vertex $v_j\in V_{t_j}$ other than $p_j$ for every $j$. Define $V^B_{t_j}=V_{t_j}\setminus\{p_j,v_j\}$. We write $A_j$ for the graph vertices behind $v_j$, and $B_j$ for the graph vertices behind the vertices in $V^B_{t_j}$. By Lemma~\ref{lem:behind}(1) at $b$ and at $t_j$, $A_j\cup B_j$ is the set of graph vertices in the branch of $b$ toward $t_j$, and these sets partition all graph vertices since $b$ is a \junction. So $A=\bigsqcup_j A_j$ and its complement is $B=\bigsqcup_j B_j$. The graph state has $S_A=\operatorname{rank}_{\mathbb{F}_2}\Gamma_{AB}$ (Section~\ref{sec:intro_quantum_to_qasst}).

For sets $X$ and $Y$ of graph vertices, we write $X\sim Y$ if $G$ has an edge between $X$ and $Y$. We write $A_j\sim b$ if $A_j$ has a neighbor in another branch of $b$, so outside $A_j\cup B_j$, and $B_j\sim b$ similarly. Every such edge passes through $b$. The three \emph{connection bits} of $t_j$ are $[A_j\sim B_j]$, $[A_j\sim b]$ and $[B_j\sim b]$.

\begin{lemma}[Connection bits]
\label{lem:connection-bits}
In $Q_{t_j}$, consider the three parts of vertices $\{v_j\}$, $\{p_j\}$, and $V^B_{t_j}$. Then $A_j\sim B_j$ exactly if $v_j$ is adjacent to a vertex in $V^B_{t_j}$, $A_j\sim b$ exactly if $p_j$ is adjacent to $v_j$, and $B_j\sim b$ exactly if $p_j$ is adjacent to a vertex in $V^B_{t_j}$. Two parts are adjacent exactly if $t_j$ is a clique or one of them contains the center of the star, so the connection bits are
\begin{center}
\small\setlength{\tabcolsep}{2pt}
\begin{tabular}{lcccc}
    \config of $t_j$ & $\role{t_j}{b}$ & $A_j\sim b$ & $A_j\sim B_j$ & $B_j\sim b$\\\hline
    clique & $\stC$ & $1$ & $1$ & $1$\\
    star facing $b$ & $\rsc$ & $1$ & $0$ & $1$\\
    star at $v_j$ & $\rss$ & $1$ & $1$ & $0$\\
    star elsewhere & $\rss$ & $0$ & $1$ & $1$
\end{tabular}
\end{center}
Here ``star at $v_j$'' is the star centered at $v_j$, and ``star elsewhere'' is a star centered at a vertex in $V^B_{t_j}$.
\end{lemma}
\begin{proof}
The graph vertices outside $A_j\cup B_j$ are those behind $p_j$. So each of the three statements compares the graph vertices behind two disjoint sets of vertices of $Q_{t_j}$. By Lemma~\ref{lem:through-node} they are joined by an edge of $G$ exactly if some vertex of the first set is adjacent in $Q_{t_j}$ to some vertex of the second, since all sets $R(w)$ are non-empty (Lemma~\ref{lem:behind}(3)). The set $V^B_{t_j}$ is non-empty because $|V_{t_j}|\ge 3$. In a clique, all vertices are adjacent; in a star, only the pairs containing the center are adjacent, which gives the table.
\end{proof}

\begin{lemma}[Reduction to the \junction]
\label{lem:probe-reduction}
Let $\Gamma_b$ be the $k\times k$ matrix over $\mathbb{F}_2$ with entries $(\Gamma_b)_{ij}=[A_i\sim B_j]$. Then $\operatorname{rank}\Gamma_{AB}=\operatorname{rank}\Gamma_b$, with
\begin{align}
    (\Gamma_b)_{ij} \;=\;& [i=j]\,[A_i\sim B_i]\nonumber\\
    &+\, [i\neq j]\,[A_i\sim b]\;\mathrm{Adj}(Q_b)_{ij}\;[B_j\sim b],
\end{align}
where $\mathrm{Adj}(Q_b)_{ij}=1$ if $q_i$ and $q_j$ are adjacent in $Q_b$.
\end{lemma}
The first term records whether there is an edge from $A_i$ to $B_i$ inside the branch, and the second whether there is one from $A_i$ to $b$, across $Q_b$, and into $B_j$.
\begin{proof}
We call a graph vertex of $A_i$ a \emph{frontier vertex} if it has a neighbor outside $A_i$, define frontier vertices of $B_j$ in the same way, and write $F(X)$ for the set of frontier vertices of $X$. Since $G$ is connected, every $A_i$ and every $B_j$ contains a frontier vertex. By Lemma~\ref{lem:node-side}, applied at $t_i$ with $W=\{v_i\}$ and at $t_j$ with $W=V^B_{t_j}$, all frontier vertices of $A_i$ have the same neighbors outside $A_i$, and all frontier vertices of $B_j$ have the same neighbors outside $B_j$.

Let $u\in A_i$ and $u'\in B_j$. If $u\sim u'$, both are frontier vertices and $A_i\sim B_j$. Conversely, let $u$ and $u'$ be frontier vertices, and let $A_i\sim B_j$, through an edge $xx'$ with $x\in A_i$ and $x'\in B_j$. Then $u$ has the same neighbors outside $A_i$ as $x$, so $u\sim x'$, and $u'$ has the same neighbors outside $B_j$ as $x'$, so $u'\sim u$. From this iff statement it follows that
\begin{equation}
    \Gamma_{uu'}=[u\in F(A_i)]\;[A_i\sim B_j]\;[u'\in F(B_j)],
\end{equation}
so $\Gamma_{AB}=E\,\Gamma_b\,D$, where $E_{ui}=[u\in F(A_i)]$ and $D_{ju'}=[u'\in F(B_j)]$. The columns of $E$ and the rows of $D$ are non-zero with pairwise disjoint supports, so $E$ has full column rank and $D$ has full row rank. It follows that $\operatorname{rank}\Gamma_{AB}=\operatorname{rank}\Gamma_b$.

It remains to compute $(\Gamma_b)_{ij}$. For $i=j$, it is $[A_i\sim B_i]$. For $i\neq j$, the sets $A_i$ and $B_j$ lie behind the different vertices $q_i$ and $q_j$ of $b$. By Lemma~\ref{lem:through-node}, applied at $b$, they are joined by an edge exactly if $A_i\cap R(q_i)$ and $B_j\cap R(q_j)$ are non-empty and $q_i\sim q_j$. By the same lemma, a graph vertex of $A_i$ has a neighbor in another branch of $b$ exactly if it lies in $R(q_i)$, since $q_i$ has a neighbor in $Q_b$ and all sets $R(w)$ are non-empty (Lemma~\ref{lem:behind}(3)). So $A_i\cap R(q_i)\neq\emptyset$ exactly if $A_i\sim b$, and likewise $B_j\cap R(q_j)\neq\emptyset$ exactly if $B_j\sim b$. Hence $(\Gamma_b)_{ij}=[A_i\sim b]\,\mathrm{Adj}(Q_b)_{ij}\,[B_j\sim b]$ for $i \neq j$.
\end{proof}

\begin{proof}[Proof of Theorem~\ref{thm:probe-cut}]
In the entire proof, matrices are over $\mathbb{F}_2$, so entries are treated modulo $2$.
By Lemma~\ref{lem:probe-reduction}, $S_A=\operatorname{rank}\Gamma_b$. Since $b$ is \ajunction, it is either a clique or a star facing one of its neighbors. We next consider these cases separately.

(i) \emph{The junction $b$ is a clique.} It follows that $\mathrm{Adj}(Q_b)_{ij}=1$ for all $i\neq j$. Every neighbor has role $\rsc$ or $\rss$ toward $b$, since $\stC$--$\stC$ is not compatible, so any neighbor is either a star facing $b$, a star at $v_j$, or a star elsewhere. Let $k_{\rsc}$ be the number of neighbors that face $b$, i.e.\ have role $\rsc$ toward $b$. Then $\nu_b \equiv k-k_{\rsc} \pmod 2$, since $b$ is not a star and the neighbors with role $\rss$ contribute one each (Definition~\ref{def:nu}). By Lemma~\ref{lem:connection-bits}, if $t_j$ is a star elsewhere, i.e. pointing at a vertex in $V^B_{t_j}$, then $[A_j\sim b]=0$, and row $j$ of $\Gamma_b$ is the unit vector $\mathbf e_j$. If $t_j$ is a star at $v_j$, then $[B_j\sim b]=0$, and column $j$ is $\mathbf e_j$. In the first case, $A_j$ connects only to $B_j$, and in the second, $B_j$ connects only to $A_j$. If row $j$ is $\mathbf e_j$, adding multiples of this row to the other rows clears column $j$ except for the diagonal entry, and changes no other entry. If column $j$ is $\mathbf e_j$, the same holds with rows and columns exchanged. So deleting row $j$ and column $j$ lowers the rank by exactly one, and the remaining entries are given by the same formula for the remaining neighbors. After deleting all neighbors that do not face $b$, the remaining $k_{\rsc}\times k_{\rsc}$ matrix has the diagonal entries $[A_j\sim B_j]=0$ and the off-diagonal entries $1$, so it is $J+I$, with $J$ the all-ones matrix.
If $(J+I)x=0$, then $x=Jx=\sigma\mathbf 1$ with $\sigma=\sum_i x_i\in\{0,1\}$, so the kernel of $J+I$ is contained in $\{0,\mathbf 1\}$. Since $(J+I)\mathbf 1=(k_{\rsc}+1)\mathbf 1$, it is $\{0,\mathbf 1\}$ for odd $k_{\rsc}$ and $\{0\}$ for even $k_{\rsc}$, so $J+I$ has rank $k_{\rsc}-[k_{\rsc}\text{ odd}]$ by rank--nullity. Hence
\begin{equation}
    S_A=(k-k_{\rsc})+k_{\rsc}-[k_{\rsc}\text{ odd}]=k-[k_{\rsc}\text{ odd}],
\end{equation}
which lies in $\{k-1,k\}$ and has the parity of $k-k_{\rsc}$, i.e.\ of $\nu_b$.

(ii) \emph{The junction $b$ is a star.} We number the neighbors so that $b$ faces $t_1$, i.e.\ $q_1$ is the center of $Q_b$. Since $b$ faces $t_1$, compatibility leaves $t_1$ the roles $\stC$ and $\rsc$, so $t_1$ is a clique or a star facing $b$. Every other neighbor $t_j$ with $j\geq 2$, has role $\stC$ or $\rss$ toward $b$, so it is a clique, a star at $v_j$, or a star elsewhere. We read off the entries of $\Gamma_b$ from Lemma~\ref{lem:probe-reduction}, with the connection bits from Lemma~\ref{lem:connection-bits}. The diagonal entries are $(\Gamma_b)_{jj}=[A_j\sim B_j]$. So $(\Gamma_b)_{11}=[t_1\text{ is a clique}]$, and $(\Gamma_b)_{jj}=1$ for $j\geq 2$, since $[A_j\sim B_j]=1$ for a clique, a star at $v_j$ and a star elsewhere. For $j\geq 2$, $q_1$ and $q_j$ are adjacent in $Q_b$ and $[A_1\sim b]=[B_1\sim b]=1$, so
\begin{equation}
    (\Gamma_b)_{1j}=[B_j\sim b],\qquad (\Gamma_b)_{j1}=[A_j\sim b].
\end{equation}
For $i\neq j$ with $i,j\geq 2$, neither $q_i$ nor $q_j$ is the center of $Q_b$, so they are not adjacent, and $(\Gamma_b)_{ij}=0$. It follows that the lower right $(k-1)\times(k-1)$ block of $\Gamma_b$ is the identity.

For every $j\geq 2$, add $[B_j\sim b]$ times row $j$ to row $1$. This changes only row $1$. It clears row $1$ except the entry $(1,1)$, which becomes
\begin{equation}
     \gamma=\left( [t_1\text{ is a clique}]+\sum_{j\geq 2}[A_j\sim b]\,[B_j\sim b] \right) \bmod 2.
\end{equation}
Now column $j$ is the unit vector $\mathbf e_j$ for every $j\geq 2$. So adding $[A_j\sim b]$ times column $j$ to column $1$ clears column $1$ except the entry $(1,1)$, which remains the same. The result is the diagonal matrix with entries $\gamma,1,\dots,1$, so $S_A=k-1+\gamma$.
By Lemma~\ref{lem:connection-bits}, $[A_j\sim b]\,[B_j\sim b]=1$ for $j \geq 2$ exactly if $t_j$ is a clique. Let $k_{\stC}$ be the number of cliques among $t_2,\dots,t_k$. Then
\begin{equation}
    S_A=k-1+\bigl(([t_1\text{ is a clique}]+k_{\stC})\bmod 2\bigr),
\end{equation}
which lies in $\{k-1,k\}$. By Definition~\ref{def:nu}, $t_1$ contributes $[t_1\text{ is a clique}]$ to $\nu_b$, and every other neighbor contributes $1$ unless it is a clique, so $\nu_b \equiv [t_1\text{ is a clique}]+(k-1)-k_{\stC} \pmod 2$, which has the parity of $S_A$.

In both cases, $S_A\in\{k-1,k\}$ and $\nu_b = S_A\bmod 2$. Together, these determine $S_A$ from $k$ and $\nu_b$. The result is independent of the choice of the probe cut.
\end{proof}

\bibliography{references}

\end{document}